%% file: main.tex
\documentclass[a4paper]{article}
\usepackage[svgnames]{xcolor}
\newcommand{\red}[1]{{\color{black}#1}}
\newcommand{\blue}[1]{{\color{black}#1}}
\usepackage{amssymb,amsmath,amsthm}
\usepackage{graphicx}
\usepackage{booktabs}
\usepackage{url}
\usepackage[english]{babel}
\usepackage{amsmath}
\usepackage{amssymb}
\usepackage{amsthm}
\usepackage{graphicx}
\usepackage{mathtools}
\usepackage{stmaryrd}
\usepackage{fullpage}

\usepackage[small, sc]{titlesec}
\graphicspath{{fig/}}
\input{defs.tex}
\usepackage{hyperref}
\hypersetup{
colorlinks,
linkcolor={red!50!black},
citecolor={blue!50!black},
urlcolor={blue!80!black}
}

\title{\textsc{
		Electro--elasticity and buckling of dielectric-elastomer bilayer tubes under voltage and pressure actuation
	}
}

\author{ \textsc{D. Riccobelli}$^{1,}$\thanks{These authors equally contributed to the work}\quad$\cdot$\quad\textsc{Y. Su}$^{2,}$\footnotemark[1]\quad$\cdot$\quad\textsc{Y. Fan}$^3\quad\cdot\quad$\textsc{P. Ciarletta}$^{4,}$\thanks{\href{mailto:pasquale.ciarletta@polimi.it}{
			\texttt{pasquale.ciarletta@polimi.it}}}
	\bigskip\\
	\normalsize $^1$mathLab, Mathematics Area, SISSA -- International School for Advanced Studies, Trieste, Italy.\\
	\normalsize $^2$Department of Engineering Mechanics, Zhejiang University, Hangzhou, P.R. China.\\
	\normalsize $^3$School of Aerospace Engineering, Xi'an Jiaotong University, Xi'an, P.R. China.\\
	\normalsize $^4$MOX -- Dipartimento di Matematica, Politecnico di Milano, Milano, Italy.
}
\date{}

\begin{document}

\maketitle

\begin{abstract}
	The deformation of dielectric-elastomer tubes under electrical and mechanical loading is governed by competition between large actuation and buckling. We investigate a bilayer tube comprising an active dielectric inner layer bonded to a passive elastic outer layer, with both materials described by Gent elasticity. Finite cylindrical equilibria provide the base states for a three-dimensional incremental electroelastic analysis. A Stroh formulation with conditional impedance matrices determines the critical circumferential and axial modes under axial, voltage and pressure loading. Nonlinear finite element continuation then follows representative post-buckling branches.\\
	\noindent Applied voltage shifts the compressive buckling thresholds and can induce instability under axial extension. The passive layer enlarges the stability region, changes the selected modes and, at sufficient thickness for the parameters examined, suppresses the extension-induced instability. The same layer increases the load required to achieve a prescribed deformation, exposing a trade-off between actuation and stability. Beyond onset, axial-stretch control produces a subcritical branch with a turning point and axial-force relaxation, whereas negative-pressure control produces a supercritical, axially uniform two-lobed mode. Voltage control yields a non-axisymmetric branch accompanied by axial-force relaxation. The nonlinear onset agrees with the incremental prediction in all three cases. The resulting maps enable the design of tubular dielectric actuators with large, controllable deformations and tailored resistance to buckling.
\end{abstract}

\section{Introduction}

Dielectric elastomers (DEs) are soft insulating materials capable of large deformation under an applied electric field. When placed between compliant electrodes, they form deformable capacitors that convert electrical input into mechanical motion; changes in their geometry and capacitance can also be used for sensing and electromechanical energy conversion \cite{Pelrine_2000,Dorfmann_2014}. Their compliance, low mass, and ability to conform to curved surfaces have motivated applications in soft actuators, tactile interfaces, and stretchable sensors \cite{Pelrine_2000,ZhuGiffneyAw_2022}. These functions extend beyond the response of a material specimen: the displacement, force, and sensitivity delivered by a device depend on its shape and on the constraints imposed by the surrounding structure. Tubular actuators developed for refreshable Braille displays provide a concrete example of how geometric design translates DE deformation into a useful mechanical output \cite{Chakraborti_2012}.

Large deformation is central to both the promise and the mechanics of DE devices. Under voltage control, deformation changes the thickness of the active dielectric and consequently the electric field acting within it. The associated electromechanical feedback can amplify actuation and generate strongly nonlinear responses, including snap-through \cite{Li_2013}. At high stretches, the finite extensibility of the polymer network introduces strain stiffening and changes the balance between electrical and elastic forces \cite{Gent_1996}. Mechanical prestress, boundary constraints, and device geometry further influence this balance. Consequently, the same material can exhibit markedly different responses when the loading path or its structural environment changes. Understanding these interactions is essential for choosing an operating range and for using pronounced changes of shape as part of an actuator's function.

Among DE architectures, tubes offer a direct way to combine electrical actuation with the mechanics of a pressurized cavity. A voltage applied across the wall interacts with internal pressure and axial loading, while the cylindrical geometry couples changes in wall thickness, lumen radius, and axial stretch. These quantities have distinct practical roles: the lumen size and radial displacement matter when a tube interacts with a fluid or a surrounding body, whereas axial extension and transmitted force determine the output of many tubular actuators. The radial variation of deformation and electric field also makes the tube a genuinely three-dimensional electroelastic structure. Its response depends on wall thickness and end constraints as well as on the imposed electrical and mechanical loads \cite{Zhu_2010_tube,GhoshBasu_2021_tube}.

The mechanics of single-layer DE tubes has consequently been studied under a range of loading conditions. Early analyses addressed large deformation and electromechanical instability in tubular actuators \cite{Zhu_2010_tube}. Subsequent work examined buckling of electroactive hollow cylinders and bifurcation of thick-walled tubes under a radial electric field \cite{Su_2016_tube,MelnikovOgden_2018_tube}. Circumferential modes and the competition between distinct instabilities have shown that a loss of the cylindrical configuration cannot generally be characterized by a single deformation pattern \cite{BortotShmuel_2018_tube,Su_2020_instability_tube}. Combined voltage, pressure, and axial loading have also been considered for DE tubes with nonlinear elastic response, including the effects of these loads on snap-through and loss of tension \cite{LiuHanXingYong_2022}. Together, these studies establish the importance of both the loading protocol and the range of admissible deformation modes.

Deformation after the first instability is equally relevant to the function of a soft tube. Experiments on voltage-actuated tubes under pressure and axial loading have demonstrated electromechanical phase transitions involving the coexistence of bulged and unbulged portions \cite{An_2015}. Theoretical studies have addressed the bifurcation and propagation of localized bulges under coupled electrical and mechanical loading \cite{Lu_2015_tube,GhoshBasu_2021_tube}. Such localized states differ from circumferential changes of cross-sectional shape or other distributed buckling patterns: each redistributes deformation and load through the structure in a different way. The distinction matters for devices designed to maintain a regular lumen and for devices intended to produce a prescribed change of shape. It also places the finite-amplitude configuration, as well as the onset of instability, within the design problem.

A passive elastic coating adds a structural means of controlling this behaviour. By bonding an active DE tube to a surrounding elastic layer, one can change the mechanical environment of the active material through layer thickness and stiffness while retaining electrical actuation in the inner tube. Studies of multilayer electroactive tubes have examined how coating properties and boundary constraints influence their electromechanical response \cite{Bortot_2019_multilayer}; graded tubes provide another example of how variation across the wall affects bifurcation \cite{Zhou_2020_graded_tube}. In purely mechanical inflated bilayers, layer properties have been shown to influence localized bulging \cite{Liu_2019_bilayer_bulging,Ye_2019_bilayer_bulging}. The axisymmetric vibration and stability of dielectric--elastic tubular bilayers have also been investigated \cite{Almamo_2024_bilayer}. More broadly, studies of layered electroactive shells illustrate the connection between material architecture and controllable morphing \cite{Su_2023_balloons}.

In this work, we investigate a bilayer tube formed by a voltage-actuated DE inner layer and a passive elastic sheath under internal pressure and axial loading. Our objective is to determine how the coating thickness and stiffness interact with the loading path to govern cylindrical actuation, the competition between axial and circumferential buckling modes, and the finite-amplitude shapes that develop after bifurcation. This brings the electromechanical response, mode selection, and post-buckling morphology into a single structural setting, extending the picture provided by studies of uncoated DE tubes, mechanically inflated bilayers, and axisymmetric coated tubes. The aim is to relate material architecture and loading to both the operating range and the attainable shapes of composite tubular actuators.\\

The article is organised as follows. Section~2 introduces the electroelastic model and boundary conditions. Section~3 considers cylindrical configurations. Section~4 addresses their stability under the prescribed loading conditions. Section~5 considers post-buckling configurations. Section~6 discusses the implications and concludes the paper.

\section{Nonlinear electroelastic model}
In this Section, we describe the kinematics of the bilayer tube and we analyze the cylindrical configurations exhibited by the system. Note that throughout the paper, the formulas presented without superscripts apply to DE materials. The corresponding formulas for elastic materials can be obtained by removing the terms associated with the electric field.
\subsection{Geometry and notation}
We consider a hollow tube in a three-dimensional Euclidean space $\mathbb{E}^3$, whose initial internal and external radii are $R_i$ and $R_o$, respectively, and let $\mathcal{B}_0\subset \mathbb{E}^3$ be the region occupied by the tube.

Consider a cylindrical reference frame centered on the axis of the cylinder, where $R,\,\Theta,\,Z$ denote the cylindrical coordinates of the generic material point $\vect{X}\in\mathcal{B}_0$. We indicate by $(\vect{e}_R,\,\vect{e}_\Theta,\,\vect{e}_Z)$ the cylindrical vector basis in such a configuration.
Let $L$ be the axial length of the cylinder, so that $Z\in[-L/2,L/2]$.
The cylinder is divided into two concentric layers, whose interface is located at $R=R_m$, with $R_i\leq R_m\leq R_o$.

\begin{figure}
	\centering
	\includegraphics[width=0.7\textwidth]{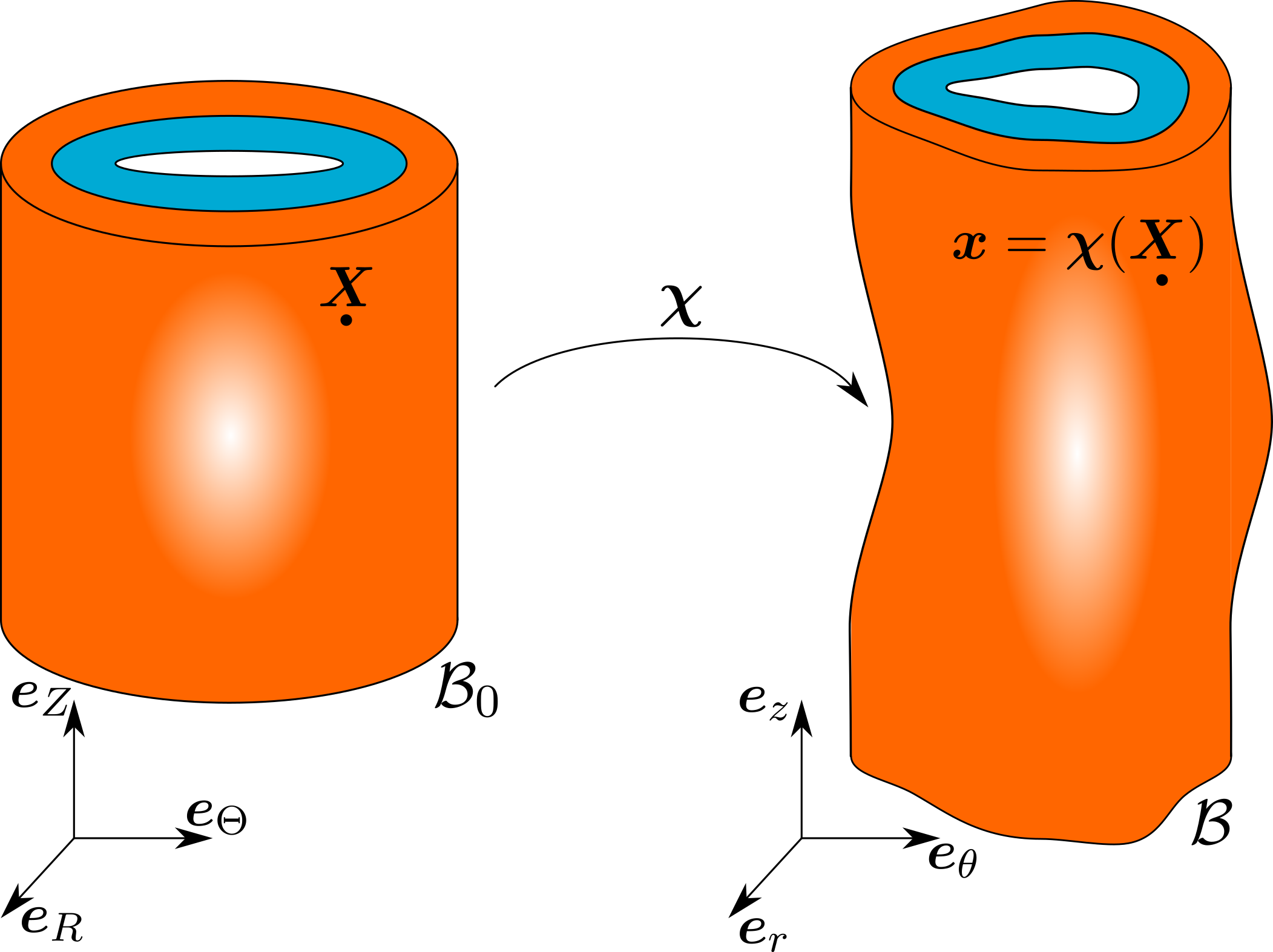}
	\caption{Reference and actual configurations of the cylindrical dielectric-elastomer bilayer.}
	\label{fig:domains}
\end{figure}

We introduce the deformation field $\vect{\chi}:\mathcal{B}_0\rightarrow\mathbb{E}^3$. We denote by $\vect{x}$ the actual position of $\vect{X}$, so that $\vect{x}=\vect{\chi}(\vect{X})$, and by $\mathcal{B} = \vect{\chi}(\mathcal{B}_0)$ the actual configuration of the tube, see Figure.~\ref{fig:domains}. Let $\vect{u}(\vect{X})=\chi(\vect{X})-\vect{X}$ be the displacement field.  We denote by $(\vect{e}_r,\,\vect{e}_\theta,\,\vect{e}_z)$ the cylindrical vector basis in the actual configuration, where $r,\,\theta,\,z$ are the actual coordinates of the generic point $\vect x$.
Let $\Grad$ and $\grad$ be the gradient operators with respect to the variable $\vect{X}$ and $\vect{x}$, respectively. We indicate by $\tens{F}$ the deformation gradient, i.e. $\tens{F} = \Grad \vect{\chi}$.

The inner layer is assumed to be a dielectric elastomer. We introduce the Eulerian electric field, denoted by $\vect{E}:\mathcal{B}\rightarrow \R^3$. Let $\phi(\vect{x})$ be the electric potential at $\vect{x}$, so that
$\vect{E} = -\grad\phi$. Its Lagrangian counterpart is given by \cite{Dorfmann_2014}
\[
	\vect{E}_L = \tens{F}^T\vect{E}.
\]
We are now ready to state the balance and the boundary conditions of the problem.

\subsection{Balance equations, boundary conditions}
We look for equilibrium solutions of the problem, so that we assume that each unknown field does not depend on time.
Let $\tens{S}$ be the nominal stress tensor. Assuming that the cylinder is not subject to external mechanical forces, the following equation holds in each layer
\begin{equation}
	\label{eq:momentum_equation}
	\Diver \tens{S} = \vect{0}.
\end{equation}

Let $\vect{D}:\mathcal{B}\rightarrow\vect{R}^3$ be the Eulerian electric displacement field, while $\vect{D}_L:\mathcal{B}_0\rightarrow\vect{R}^3$ is its Lagrangian version. The two fields are linked through the following relation \cite{Dorfmann_2014}
\[
	\vect{D} = \tens{F}\vect{D}_L.
\]
By standard computations, one can show that Maxwell equations in the absence of body charges read
\begin{equation}
	\label{eq:Maxwell_ref}
	\Curl \vect{E}_L =\vect{0},\qquad\Diver\vect{D}_L=0.
\end{equation}

The cylinder is assumed to be axially stretched. In particular, $l = \lambda_z L$ where $l$ is the actual length of the cylinder and $\lambda_z$ is the mean axial stretch. At $Z=\pm L/2$, the cylinder bases are assumed to freely move along the $\vect{e}_r$ and $\vect{e}_\theta$, i.e.
\[
	\vect{e}_\alpha\cdot\tens{S}^T\vect{e}_Z=0,\qquad \alpha\in\{r,\,\theta\}.
\]
\red{Compliant electrodes are perfectly bonded to the inner surface $R=R_i$ and the layer interface $R=R_m$, so the voltage $V$ is applied across the dielectric layer only}:
\[
	\Delta \phi = \phi(R_m)-\phi(R_i)=V.
\]

\red{The passive outer layer, $R_m<R<R_o$, is treated as a perfect electrical insulator and is assumed to be free of electric fields under the adopted electrode idealization, with fringing fields neglected. It therefore contributes only an elastic constitutive response. We further assume that} the inner part of the bilayer is subject to a pressure $P$, so that
\[
	\tens{S}^T\vect{N}=-P J\tens{F}^{-T}\vect{N},
\]
where $J=\det\tens{F}$ and $\vect{N}$ is the outer normal in the reference configuration.

\subsection{Constitutive assumptions}
We assume that both layers are incompressible, so that
\begin{equation}
	\label{eq:incompressibility}
	J=\det\tens{F}=1,
\end{equation}
everywhere on $\mathcal{B}_0$.

We can introduce the following invariants

\begin{equation}\label{invariants}
	I_1 = \tr\tens{C},\qquad I_2 = \frac{I_1^2-\tr\tens{C}^2}{2},\qquad I_4=\|\vect{D}_L\|^2,\\
	I_5=\vect{D}_L\cdot\tens{C}\vect{D}_L,\qquad  I_6=\vect{D}_L\cdot\tens{C}^2\vect{D}_L.
\end{equation}

The material response is assumed to be isotropic and we postulate the existence of \red{an} energy density \red{$\Omega$} such that \cite{Dorfmann_2014}
\[
	\Omega(\tens{F},\,\vect{D}_L)=\left\{
	\begin{aligned}
		 & \Omega^\text{d}(I_1,\,I_2,\,I_4,\,I_5,\,I_6), &  & \text{if }R<R_m, \\
		 & \Omega^\text{e}(I_1,\,I_2),                   &  & \text{if }R>R_m. \\
	\end{aligned}
	\right.
\]
The nominal stress tensor and the electric field are then given by

\begin{equation}\label{nonminal-stress}
	\tens{S} = \frac{\partial \Omega}{\partial\tens{F}}-p\tens{F}^{-1},\qquad S_{ij}=\frac{\partial \Omega}{\partial F_{ji}}-p F^{-1}_{ij},\qquad
	\vect{E}_L = \frac{\partial \Omega}{\partial\vect{D}_L},
\end{equation}
\red{where} $p$ is a reactive term that imposes the incompressibility constraint \eqref{eq:incompressibility}.

For later convenience, we also introduce a constitutive law that will be analyzed into detail later on. Specifically, we take a Gent energy density for both the inner and the outer layer \cite{Gent_1996,Li_2013}
\[
	\begin{aligned}
		\Omega^\text{d} & = -\frac{\mu^\text{d} G^\text {d}}{2}\log\left(1-\frac{I_1-3}{G^\text{d}}\right)+\frac{I_5}{2\epsilon}, \\
		\Omega^\text{e} & = -\frac{\mu^\text{e} G^\text {e}}{2}\log\left(1-\frac{I_1-3}{G^\text{e}}\right),
	\end{aligned}
\]
where $\mu^\text{d}$ and $\mu^\text{e}$ are the shear moduli of the two layers, $G^\text{d}>0$ and $G^\text{e}>0$ are two material parameters regulating the strain stiffening of the medium ($\Omega^\ell\rightarrow+\infty$ as $I_1-3\rightarrow G^\ell$, with $\ell\in \{\text{d},\,\text{e}\}$). Finally, $\epsilon>0$ is the dielectric permittivity of the inner layer.

The displacement and the normal traction must be continuous at the interface between the two layers, so that
\[
	\llbracket\tens{S}^T\vect{N}\rrbracket=\vect{0},\qquad\llbracket\vect{u}\rrbracket=\vect{0},
\]
where $\llbracket\cdot\rrbracket$ denotes the jump operator across the interface $R=R_m$.

\section{Cylindrical configurations}
As sketched in Figure. \ref{fig:domains}, when subject to the combined action of a voltage
$V$ through the thickness, an internal pressure $P$ on the inner face and an axial mechanical force $F$ along the length, the tubular bilayer deforms into the current region which is characterized by the deformed inner, interfacial and outer radii $r_i$, $r_m$ and $r_o$, respectively, through the following deformation
\begin{equation}
	R^2-R_i^2=\lambda_{z}\left(r^2-r_i^2\right), \quad \theta=\Theta, \quad z=\lambda_{z} Z.
\end{equation}
Then the deformation gradient reads
\begin{equation}
	\tens{F}=\left[\begin{array}{ccc}
			\lambda^{-1} \lambda_z^{-1} & 0       & 0         \\
			0                           & \lambda & 0         \\
			0                           & 0       & \lambda_z
		\end{array}\right],
\end{equation}
where $\lambda=r/R$ is the circumferential stretch. Obviously, we have
\begin{equation}
	\lambda_i=\frac{r_i}{R_i}, \quad \lambda_o=\frac{r_o}{R_o}, \quad \lambda_m=\frac{r_m}{R_m},
\end{equation}
and the following relationships hold,
\begin{equation}\label{stretch-relationships}
	\lambda_m=\sqrt{\frac{1}{\lambda_z}\left[1-\left(t^\text{d}\right)^2+\lambda_z \lambda_i^2\left(t^\text{d}\right)^2\right]}, \qquad \lambda_o=\sqrt{\frac{1}{\lambda_z}\left[1-\left(t^\text{e}\right)^2+\lambda_z \lambda_m^2\left(t^\text{e}\right)^2\right]},
\end{equation}
where $t^\text{d}=R_i/R_m$ and $t^\text{e}=R_m/R_o$ are the aspect ratios of the DE and elastic layers, respectively.

From Eq. \eqref{invariants}, the invariants can be obtained as
\begin{equation}
	I_1=\lambda^2+\lambda^{-2} \lambda_z^{-2}+\lambda_z^2, \quad I_2=\lambda_z^{-2}+\lambda^{-2}+\lambda^2 \lambda_z^2, \quad I_4=D_R^2, \quad I_5=\lambda^{-2} \lambda_z^{-2} D_R^2, \quad I_6=\lambda^{-4} \lambda_z^{-4} D_R^2,
\end{equation}
where $D_R$ is the only non-zero component of the nominal electric displacement $\vect D_L$.

Obviously, the deformation has only three independent variables: $\lambda,\ \lambda_z$ and $D_R$. We then introduced the refuced energy functions defined by
\begin{equation}
	W^\text{e}\left(\lambda, \lambda_z\right)=\Omega^\text{e}\left(I_1, I_2\right), \quad W^\text{d}\left(\lambda, \lambda_z, D_R\right)=\Omega^\text{d}\left(I_1, I_2, I_4, I_5, I_6\right).
\end{equation}

As a result, the only non-zero component of the true electric field can be derived as
\begin{equation}
	E_r=\lambda \lambda_z \frac{\partial W^\text{d}}{\partial D_R}.
\end{equation}
Then the applied voltage can be obtained as
\begin{equation}\label{stretch-voltage}
	V=-\int_{r_i}^{r_m} E_r \mathrm{~d} r=-\int_{r_i}^{r_m} \lambda \lambda_z \frac{\partial W^\text{d}}{\partial D_R} \mathrm{~d} r.
\end{equation}

The Maxwell equation reads
\begin{equation}
	\operatorname{div} \boldsymbol{D}=\frac{1}{r} \frac{\partial\left(r D_r\right)}{\partial r}=0
\end{equation}
which means that $rD_r$ is a constant.

Let $\boldsymbol{\tau}$ denote the true stress tensor, then from Eq. \eqref{nonminal-stress} and use the relationship $\boldsymbol{\tau}=\tens{F} \tens{S}$, we further obtain the non-zero components of the Cauchy stress as
\begin{equation}\label{cauchy-dielectric}
	\begin{aligned}
		 & \tau_{r r}^\text d=2 \lambda^{-2} \lambda_z^{-2} \Omega_1^\text d+2\left(\lambda^2+\lambda_z^2\right) \lambda^{-2} \lambda_z^{-2} \Omega_2^\text d+2 \lambda^{-2} \lambda_z^{-2} D_R^2 \Omega_5^\text d+4 \lambda^{-4} \lambda_z^{-4} D_R^2 \Omega_6^\text d-p^\text d, \\
		 & \tau_{\theta \theta}^\text d=2 \lambda^2 \Omega_1^\text d+2\left(\lambda^{-2} \lambda_z^{-2}+\lambda_z^2\right) \lambda^2 \Omega_2^\text d-p^\text d,                                                                                                                   \\
		 & \tau_{z z}^\text d=2 \lambda_z^2 \Omega_1^\text d+2 \lambda_z^2\left(\lambda^2+\lambda^{-2} \lambda_z^{-2}\right) \Omega_2^\text d-p^\text d,
	\end{aligned}
\end{equation}
in the DE layer, and
\begin{equation}\label{cauchy-elastic}
	\begin{aligned}
		 & \tau_{r r}^\text e=2 \lambda^{-2} \lambda_z^{-2} \Omega_1^\text e+2\left(\lambda^2+\lambda_z^2\right) \lambda^{-2} \lambda_z^{-2} \Omega_2^\text e-p^\text e, \\
		 & \tau_{\theta \theta}^\text e=2 \lambda^2 \Omega_1^\text e+2\left(\lambda^{-2} \lambda_z^{-2}+\lambda_z^2\right) \lambda^2 \Omega_2^\text e-p^\text e,         \\
		 & \tau_{z z}^\text e=2 \lambda_z^2 \Omega_1^\text e+2 \lambda_z^2\left(\lambda^2+\lambda^{-2} \lambda_z^{-2}\right) \Omega_2^\text e-p^\text e,
	\end{aligned}
\end{equation}
in the elastic layer, respectively. It is straightforward that
\begin{equation}\label{stress-relationship}
	\tau_{r r}-\tau_{\theta \theta}=-\lambda \frac{\partial W}{\partial \lambda}, \qquad \tau_{zz}-\tau_{r r}=\lambda_z \frac{\partial W}{\partial \lambda_z}.
\end{equation}

The equilibrium equation \eqref{eq:momentum_equation} reduces to
\begin{equation}\label{equilibrium-simplification}
	\frac{\partial \tau_{r r}}{\partial r}+\frac{1}{r}\left(\tau_{r r}-\tau_{\theta \theta}\right)=0.
\end{equation}

From Eqs. \eqref{stress-relationship}$_1$ and \eqref{equilibrium-simplification}, we establish the following relationship
\begin{equation}\label{stress-energy}
	\frac{\partial \tau_{r r}}{\partial r}=\frac{\lambda}{r} \frac{\partial W}{\partial \lambda}.
\end{equation}

Combining the boundary conditions
\begin{equation}
	\tau^\text d_{rr}\left(\lambda_i\right)=-P, \quad \tau_{rr}^\text e\left(\lambda_o\right)=0,
\end{equation}
and Eq. \eqref{stress-energy}, the normal stress of the bilayer can be obtained as

\begin{equation}\label{ridial-stress}
	\begin{array}{ll}
		\tau_{r r}^\text d=\int_{\lambda_i}^\lambda \frac{\partial W^\text d}{\partial \lambda} \frac{1}{1-\lambda_z \lambda^2} \mathrm{~d} \lambda-P \qquad  & \text { at the DE layer, }      \\[10pt]
		\tau_{r r}^\text e=-\int_\lambda^{\lambda_o} \frac{\partial W^\text e}{\partial \lambda} \frac{1}{1-\lambda_{z} \lambda^2} \mathrm{~d} \lambda \qquad & \text { at the elastic layer. }
	\end{array}
\end{equation}
Note that we have used the following equality
\begin{equation}
	\frac{\mathrm{d} r}{\mathrm{~d} \lambda}=\frac{r}{\lambda\left(1-\lambda_{z} \lambda^2\right)}.
\end{equation}

We assume that the DE and elastic layers are perfectly bonded. Then the continuity of the normal stress field at the bonded interface requires $\tau_{r r}^\text d\left(r_m\right)=\tau_{r r}^\text e\left(r_m\right)$, i.e.
\begin{equation}\label{bc-deformation}
	\int_{\lambda_i}^{\lambda_m} \frac{\partial W^\text d}{\partial \lambda} \frac{1}{1-\lambda_{z} \lambda^2} \mathrm{~d} \lambda+\int_{\lambda_m}^{\lambda_o} \frac{\partial W^\text e}{\partial \lambda} \frac{1}{1-\lambda_{z} \lambda^2} \mathrm{~d} \lambda-P=0.
\end{equation}

During the deformation, the axial force that needs to be applied at the two faces of the tube with closed ends is
\begin{equation}
	F=2 \pi \int_{r_i}^{r_m} \tau_{z z}^\text d r \mathrm{~d} r+2 \pi \int_{r_m}^{r_o} \tau_{z z}^\text e r \mathrm{~d} r-\pi r_i^2 P.
\end{equation}

Once the inner pressure $P$, voltage $V$ and material energy functions $W^\ell\ (\ell \in\{\mathrm{d}, \mathrm{e}\})$ are prescribed, the deformation stretches $\lambda_i$, $\lambda_m$ and $\lambda_o$ can be fully determined from Eqs. \eqref{stretch-relationships}, \eqref{stretch-voltage} and \eqref{bc-deformation}. Then the ridial stresses of the material can be obtained from Eq. \eqref{ridial-stress}, and the circumferential and axial stresses can be derived from Eq. \eqref{stress-relationship}.

\section{Stability analysis}

\subsection{Incremental problem}
In this section, we study the buckling instability behavior of the bilayer tube by using the linearized incremental theory \cite{dorfmann2010nonlinear}.

Upon the finitely deformed configuration, we superimpose a 3D small harmonic inhomogeneous incremental deformation ${\vect u}={u}_r(r, \theta,z) \boldsymbol{e}_r+{u}_\theta(r, \theta,z) \boldsymbol{e}_\theta+{u}_z(r, \theta,z) \boldsymbol{e}_z$ along with an incremental electric displacement $\dot{\vect{D}}=\dot{D}_r(r, \theta,z) \boldsymbol{e}_r+\dot{D}_\theta(r, \theta,z) \boldsymbol{e}_\theta+\dot{D}_z(r, \theta,z) \boldsymbol{e}_z$. Here and in the following the incremental quantities are denoted by a dot.

The incremental motion of the material is governed by the incremental equilibirum and incompressibility, which read
\begin{equation}\label{incremental-equilibrium}
	\operatorname{div} \dot{\boldsymbol{T}}=\mathbf{0}, \quad \operatorname{div} \dot{\boldsymbol{D}}=0, \quad \operatorname{curl} \dot{\boldsymbol{E}}=0, \quad \operatorname{div} \boldsymbol{u}=0.
\end{equation}
Here $\dot{\boldsymbol{T}}=\mathcal{A}(\operatorname{grad} \boldsymbol{u})+\vect{\Gamma} \dot{\boldsymbol{D}}+p(\operatorname{grad} \boldsymbol{u})-\dot{\boldsymbol{p}} \boldsymbol{I}$ and $\dot{\boldsymbol{E}}=\boldsymbol{\Gamma}^T(\operatorname{grad} \boldsymbol{u})+\boldsymbol{K} \dot{\boldsymbol{D}}$ are the incremental forms of Cauchy stress and true electric field, respectively,  and $\mathcal{A}$, $\vect\Gamma$ and $\vect K$ are, respectively, fourth-, third- and second-order tensors, which we refer to as ‘electroelastic moduli tensors’.

Next, we introduce an incremental electric potential $\dot\phi$ to rewrite the incremental electric field as $\dot{\boldsymbol{E}}=-\operatorname{grad} \dot{\phi}$, then Eq. \eqref{incremental-equilibrium}$_3$ can be satisfied automatically.

We assume that there is no incremental traction on the inner and outer surfaces of the bilayer. Then the incremental boundary conditions on the surfaces $r=r_i$ and $r=r_o$ read
\begin{equation}\label{incremental-bc_inner}
	\dot{T}_{r r}^\text d=P \frac{\partial u_r}{\partial r}+\dot{P}, \quad \dot{T}_{ r \theta}^\text d=\frac{P}{r}\left(\frac{\partial u_r}{\partial \theta}-u_\theta\right), \quad \dot{T}_{r z}^\text d=P \frac{\partial u_r}{\partial z}, \qquad \dot{\phi}=0,\end{equation}
and
\begin{equation}\label{incremental-bc_outer}
	\dot{T}_{r r}^\text e=\dot{T}_{ r \theta}^\text e=\dot{T}_{ r z}^\text e=0,\end{equation}
respectively. Note here that the inner pressure $P$ is prescribed thus $\dot{P} \equiv 0$.

\blue{Perfect bonding requires continuity of the three displacement components and the three traction components across the interface, while the fixed-voltage interfacial electrode imposes zero incremental electric potential. Since the electrode charge can adjust through the voltage source, continuity of the normal incremental electric displacement is not required, so the interface conditions at $r=r_m$ read}

\begin{equation}\label{incremental-interface}\begin{array}{llll}
		u_r^\text d=u_r^\text e,                     & \qquad u_\theta^\text d=u_\theta^\text e,                     & \qquad u_z^\text d=u_z^\text e,                     &                      \\
		\dot{T}_{r r}^\text d=\dot{T}_{r r}^\text e, & \qquad \dot{T}_{r \theta}^\text d=\dot{T}_{r \theta}^\text e, & \qquad \dot{T}_{r z}^\text d=\dot{T}_{r z}^\text e, & \qquad \dot{\phi}=0.
	\end{array}\end{equation}

Eqs. \eqref{incremental-equilibrium}-\eqref{incremental-interface} consist the governing equations of the incremental boundary value problem. The solutions can be assumed in the form
\begin{equation}\label{incremental-solution}\begin{array}{ll}
		u_r=U_r(r) \cos (n \theta) \cos (k z),                     & \qquad u_\theta=U_\theta(r) \sin (n \theta) \cos (k z),                     \\
		u_z=U_z(r) \cos (n \theta) \sin (k z),                     & \qquad  \dot{\phi}=\Phi(r) \cos (n \theta) \cos (k z),                      \\
		\dot{T}_{ r r}=\Sigma_{r r}(r) \cos (n \theta) \cos (k z), & \qquad  \dot{T}_{r \theta}=\Sigma_{r \theta}(r) \sin (n \theta) \cos (k z), \\
		\dot{T}_{ r z}=\Sigma_{r z}(r) \cos (n \theta) \sin (k z), & \qquad  \dot{D}_{ r}=\Delta(r) \cos (n \theta) \cos (k z),
	\end{array}\end{equation}
where $U_T,\ U_\theta,\ U_z,\ \Phi,\ \Sigma_{r r},\ \Sigma_{r \theta},\ \Sigma_{r z}$ and $\Delta_{\mathrm{r}}$ are scalar functions of $r$ only, $n=0,\ 1,\ ...$ is the circumferential wavenumber, and $k$ is the axial wavenumber.

Using Eq. \eqref{incremental-solution} to rewrite the governing equations \eqref{incremental-equilibrium}-\eqref{incremental-interface} to get the following first-order differential system
\begin{equation}\label{stroh}
	\frac{\mathrm{d}}{\mathrm{d} r} \boldsymbol{\eta}(r)=\frac{1}{r} \mathbf{N}(r) \boldsymbol{\eta}(r)=\frac{1}{r}\left[\begin{array}{ll}
			\mathbf{N}_1 & \mathbf{N}_2 \\
			\mathbf{N}_3 & \mathbf{N}_4
		\end{array}\right] \boldsymbol{\eta}(r),
\end{equation}
where $\boldsymbol{\eta}(r)=\left[\begin{array}{llllllll}U_r & U_\theta & U_z & r \Delta_r & r \Sigma_{r r} & r \Sigma_{r \theta} & r \Sigma_{r z} & \Phi\end{array}\right]^{\mathrm{T}}=\left[\begin{array}{ll}\vect{U} & \vect{S}\end{array}\right]^{\mathrm{T}}$ is the Stroh vector, with $\boldsymbol{U}=\left[\begin{array}{llll}U_r & U_\theta & U_z & r \Delta_r\end{array}\right]^{\mathrm{T}}$ and $\boldsymbol{S}=\left[\begin{array}{llll}r \Sigma_{r r} & r \Sigma_{r \theta} & r \Sigma_{r z} & \Phi\end{array}\right]^{\mathrm{T}}$ being the generalized displacement and traction vectors, respectively, $	\mathbf{N}$ is the Stroh matrix, with the four 4$\times$4 sub-blocks $	\mathbf{N}_1$, $	\mathbf{N}_2$, $	\mathbf{N}_3$ and $	\mathbf{N}_4$ given by
\begin{equation}\begin{array}{l}
		\mathbf{N}_1=\left[\begin{array}{cccc}
				                   -1                                                                                                                                   & -n                                                            & -kr & 0 \\
				                   \frac{n\left(\gamma_{12}-\tau_{r r}\right)}{\gamma_{12}}                                                                             & \frac{\gamma_{12}-\tau_{r r}}{\gamma_{12}}                    & 0   & 0 \\
				                   \frac{kr\left(\gamma_{13}-\tau_{r r}\right)}{\gamma_{13}}                                                                            & 0                                                             & 0   & 0 \\
				                   -\left(\frac{\Gamma_{122}}{K_{22}} \frac{n^2}{\gamma_{12}}+\frac{\Gamma_{133}}{K_{33}} \frac{k^2 r^2}{\gamma_{13}}\right) \tau_{r r} & -\frac{n \tau_{r r}}{\gamma_{12}} \frac{\Gamma_{122}}{K_{22}} & 0   & 0
			                   \end{array}\right] \text {, }                                                                                                                                                                        \\
		\mathbf{N}_2=\left[\begin{array}{cccc}
				                   0 & 0                                                 & 0                                                  & 0                                                                                                                                                                           \\
				                   0 & \frac{1}{\gamma_{12}}                             & 0                                                  & -\frac{n}{\gamma_{12}} \frac{\Gamma_{122}}{K_{22}}                                                                                                                          \\
				                   0 & 0                                                 & \frac{1}{\gamma_{13}}                              & -\frac{kr}{\gamma_{13}} \frac{\Gamma_{133}}{K_{33}}                                                                                                                         \\
				                   0 & \frac{n}{\gamma_{12}} \frac{\Gamma_{122}}{K_{22}} & \frac{kr}{\gamma_{13}} \frac{\Gamma_{133}}{K_{33}} & -\left(\frac{n^2}{K_{22}}+\frac{k^2 r^2}{K_{33}}+\frac{\Gamma_{122}^2}{K_{22}^2} \frac{n^2}{\gamma_{12}}+\frac{k^2 r^2}{\gamma_{13}} \frac{\Gamma_{133}^2}{K_{33}^2}\right)
			                   \end{array}\right], \\
		\mathbf{N}_3=\left[\begin{array}{cccc}
				                   \kappa_{11}               & \kappa_{12}                             & \kappa_{13}                                       & -\left(\Gamma_{111}-\Gamma_{221}\right)   \\
				                   \kappa_{12}               & \kappa_{22}                             & \kappa_{23}                                       & -n\left(\Gamma_{111}-\Gamma_{221}\right)  \\
				                   \kappa_{13}               & \kappa_{23}                             & \kappa_{33}                                       & -kr\left(\Gamma_{111}-\Gamma_{331}\right) \\
				                   \Gamma_{111}-\Gamma_{221} & n\left(\Gamma_{111}-\Gamma_{221}\right) & kr\left(\Gamma_{111}-\Gamma_{\text {331 }}\right) & -K_{11}
			                   \end{array}\right],                                                                                                                                                                                                                                                                                                                                                                                                                                    \\
		\mathbf{N}_4=\left[\begin{array}{cccc}
				                   1  & -\frac{n\left(\gamma_{12}-\tau_{rr}\right)}{\gamma_{12}} & -kr \frac{\gamma_{13}-\tau_{r r}}{\gamma_{13}} & -\tau_{r r}\left(\frac{n^2}{\gamma_{12}} \frac{\Gamma_{122}}{K_{22}}+\frac{k^2 r^2}{\gamma_{13}} \frac{\Gamma_{133}}{K_{33}}\right) \\
				                   n  & -\frac{\gamma_{12}-\tau_{rr}}{\gamma_{12}}               & 0                                              & -n \frac{\tau_{r r}}{\gamma_{12}} \frac{\Gamma_{122}}{K_{22}}                                                                       \\
				                   kr & 0                                                        & 0                                              & 0                                                                                                                                   \\
				                   0  & 0                                                        & 0                                              & 0
			                   \end{array}\right].                                                                                                                                                       \\
	\end{array}\end{equation}
Here
\begin{equation}\begin{array}{l}
		\gamma_{12}=\mathcal{A}_{1212}-\frac{\Gamma_{122}^2}{K_{22}}, \quad \gamma_{21}=\mathcal{A}_{2121}-\frac{\Gamma_{122}^2}{K_{22}},                                                                                              \\
		\gamma_{13}=\mathcal{A}_{1313}-\frac{\Gamma_{133}^2}{K_{33}}, \quad \gamma_{31}=\mathcal{A}_{3131}-\frac{\Gamma_{133}^2}{K_{33}},                                                                                              \\
		\gamma_{23}=\mathcal{A}_{2323}, \quad \gamma_{32}=\mathcal{A}_{3232},                                                                                                                                                          \\
		2 \beta_{12}=\mathcal{A}_{1111}+\mathcal{A}_{2222}-2 \mathcal{A}_{1122}-2 \mathcal{A}_{1221}+\frac{2 \Gamma_{122}^2}{K_{22}},                                                                                                  \\
		2 \beta_{13}=\mathcal{A}_{1111}+\mathcal{A}_{3333}-2 \mathcal{A}_{1133}-2 \mathcal{A}_{1331}+\frac{2 \Gamma_{133}^2}{K_{33}},                                                                                                  \\
		\kappa_{11}=n^2 \gamma_{21}+2\left(\gamma_{12}-\tau_{r r}+\beta_{12}\right)+k^2 r^2 \gamma_{31}-\frac{n^2\left(\gamma_{12}-\tau_{r r}\right)^2}{\gamma_{12}}-\frac{k^2 r^2\left(\gamma_{13}-\tau_{r r}\right)^2}{\gamma_{13}}, \\
		\kappa_{12}=n\left[2\left(\gamma_{12}-\tau_{r r}+\beta_{12}\right)+\gamma_{21}-\frac{\left(\gamma_{12}-\tau_{r r}\right)^2}{\gamma_{12}}\right],                                                                               \\
		\kappa_{13}=k r\left(\mathcal{A}_{1111}+\mathcal{A}_{2233}-\mathcal{A}_{1122}-\mathcal{A}_{1133}+p\right),                                                                                                                     \\
		\kappa_{22}=2 n^2\left(\gamma_{12}-\tau_{r r}+\beta_{12}\right)+\gamma_{21}-\frac{\left(\gamma_{12}-\tau_{r r}\right)^2}{\gamma_{12}}+k^2 r^2 \gamma_{32},                                                                     \\
		\kappa_{23}=n k r\left(\mathcal{A}_{1111}+\mathcal{A}_{2233}-\mathcal{A}_{1122}-\mathcal{A}_{1133}+\mathcal{A}_{2332}+2 p\right),                                                                                              \\
		\kappa_{33}=2 k^2 r^2\left(\gamma_{13}-\tau_{r r}+\beta_{13}\right)+n^2 \gamma_{23} ,                                                                                                                                          \\
		p=\mathcal{A}_{01212}-\mathcal{A}_{01221}-\tau_{r r} .
	\end{array}\end{equation}

{In the passive elastic layer, only the mechanical balance is required. We use $\boldsymbol U^{\mathrm e}=(U_r^{\mathrm e},U_\theta^{\mathrm e},U_z^{\mathrm e})^{\mathrm T}$ and $\boldsymbol S^{\mathrm e}=r(\Sigma_{rr}^{\mathrm e},\Sigma_{r\theta}^{\mathrm e},\Sigma_{rz}^{\mathrm e})^{\mathrm T}$. Its Stroh system has dimension $6\times6$, with $3\times3$ blocks obtained from the purely elastic incremental equations. The dielectric layer retains the eight-component state defined above.

The surface conditions \eqref{incremental-bc_inner} and \eqref{incremental-bc_outer} become
\begin{equation}\label{bc-stroh}
	\boldsymbol S^{\mathrm d}(r_i)=-P
	\begin{bmatrix}
		1 & n & kr_i & 0 \\ n&1&0&0\\ kr_i&0&0&0\\0&0&0&0
	\end{bmatrix}\boldsymbol U^{\mathrm d}(r_i),
	\qquad \boldsymbol S^{\mathrm e}(r_o)=\boldsymbol0_{3}.
\end{equation}
At $r=r_m$, the interface conditions read
\begin{equation}\label{stroh-interface}
	U_j^{\mathrm d}=U_j^{\mathrm e},\qquad
	\Sigma_{rj}^{\mathrm d}=\Sigma_{rj}^{\mathrm e}\quad(j=r,\theta,z),
	\qquad \Phi^{\mathrm d}=0.
\end{equation}

We retain the conditional-impedance formulation,
\begin{equation}\label{impedance}
	\boldsymbol S^{\mathrm d}(r)=\boldsymbol z^{\mathrm d}(r,r_i)\boldsymbol U^{\mathrm d}(r),\qquad
	\boldsymbol S^{\mathrm e}(r)=\boldsymbol z^{\mathrm e}(r,r_o)\boldsymbol U^{\mathrm e}(r),
\end{equation}
where $\boldsymbol z^{\mathrm d}$ is $4\times4$ and $\boldsymbol z^{\mathrm e}$ is $3\times3$. In each layer, substitution into the corresponding Stroh system gives
\begin{equation}\label{u1u2}
	\begin{aligned}
		\frac{\mathrm d\boldsymbol U^\ell}{\mathrm dr}
		 & =\frac1r(\boldsymbol N_1^\ell+\boldsymbol N_2^\ell\boldsymbol z^\ell)\boldsymbol U^\ell, \\
		\frac{\mathrm d(\boldsymbol z^\ell\boldsymbol U^\ell)}{\mathrm dr}
		 & =\frac1r(\boldsymbol N_3^\ell+\boldsymbol N_4^\ell\boldsymbol z^\ell)\boldsymbol U^\ell,
		\qquad \ell\in\{\mathrm d,\mathrm e\}.
	\end{aligned}
\end{equation}
Eliminating $\boldsymbol U^\ell$ yields the Riccati equation
\begin{equation}\label{riccati}
	\frac{\mathrm d\boldsymbol z^\ell}{\mathrm dr}
	=\frac1r\left(-\boldsymbol z^\ell\boldsymbol N_1^\ell-\boldsymbol z^\ell\boldsymbol N_2^\ell\boldsymbol z^\ell+\boldsymbol N_3^\ell+\boldsymbol N_4^\ell\boldsymbol z^\ell\right),
\end{equation}
with boundary values
\begin{equation}\label{z-boundary}
	\boldsymbol z^{\mathrm d}(r_i,r_i)=-P
	\begin{bmatrix}
		1 & n & kr_i & 0 \\n&1&0&0\\kr_i&0&0&0\\0&0&0&0
	\end{bmatrix},\qquad
	\boldsymbol z^{\mathrm e}(r_o,r_o)=\boldsymbol0_{3\times3}.
\end{equation}
The inner impedance is zero only when $P=0$.

Evaluating the dielectric impedance relation in Eq.~\eqref{impedance} at the interface and imposing the zero incremental electric potential condition in Eq.~\eqref{stroh-interface}, the fourth row gives
\[
	r_m\Delta_r^{\mathrm d}
	=-\frac{1}{z_{44}^{\mathrm d}(r_m,r_i)}
	\sum_{j=1}^{3}z_{4j}^{\mathrm d}(r_m,r_i)U_j^{\mathrm d},
\]
provided that $z_{44}^{\mathrm d}(r_m,r_i)\ne0$, where $U_1^{\mathrm d}=U_r^{\mathrm d}$, $U_2^{\mathrm d}=U_\theta^{\mathrm d}$, and $U_3^{\mathrm d}=U_z^{\mathrm d}$. Substituting this expression into the first three rows eliminates the electrical component and yields the effective mechanical impedance at the interface,
\begin{equation}\label{interface-schur}
	Z_{m,ij}=z_{ij}^{\mathrm d}(r_m,r_i)
	-\frac{z_{i4}^{\mathrm d}(r_m,r_i)\,z_{4j}^{\mathrm d}(r_m,r_i)}{z_{44}^{\mathrm d}(r_m,r_i)},
	\qquad i,j=1,2,3.
\end{equation}
Matching the mechanical states then gives
\begin{equation}\label{stop}
	\det\left[\boldsymbol z^{\mathrm e}(r_m,r_o)-\boldsymbol Z_m\right]=0.
\end{equation}
Thus, we integrate the dielectric impedance from $r_i$ to $r_m$ and the elastic impedance from $r_o$ to $r_m$, and vary the loading parameter until Eq.~\eqref{stop} is satisfied. Equivalently, $\boldsymbol Z_m$ can initialize outward integration of the elastic impedance, with zero outer traction as the terminal condition. At a singular impedance representation, the full linear state system can be propagated while retaining the same surface and interface conditions. Inactive components and rigid-body solutions are excluded when evaluating the neutral condition at zero circumferential or axial wavenumber.
}

Finally, the critical stretch for buckling of the solid is a function of the applied voltage, inner pressure, the buckling mode, and the material and structural parameters of the tube, i.e.,
\begin{equation}\lambda_i^c=\lambda_i^c\left(V, P, n, \blue{k}; \mu^\text d, \mu^\text e, \epsilon, t^\text d, t^\text e\right) .\end{equation}
\subsection{Constitutive assumptions and loading methods}
\subsubsection{Gent model}
For illustration, we adopt the ideal Gent dielectric mode to describe the DE layer and the Gent elastic mode to describe the elastic layer, respectively, with the energy functions of the forms
\begin{equation}\label{energies}\begin{array}{l}
		W^\text d\left(\lambda, \lambda_z, D_R\right)=-\frac{\mu^\text d G^\text d}{2} \ln \left(1-\frac{\lambda^2+\lambda^{-2} \lambda_z^{-2}+\lambda_z^2-3}{G^\text d}\right)+\frac{1}{2 \epsilon} \lambda^{-2} \lambda_z^{-2} D_R^2, \\
		W^\text e\left(\lambda, \lambda_z\right)=-\frac{\mu^\text e G^\text e}{2} \ln \left(1-\frac{\lambda^2+\lambda^{-2} \lambda_z^{-2}+\lambda_z^2-3}{G^\text e}\right),
	\end{array}\end{equation}
where $\mu^\ell$ and $G^\ell$ are the shear modulus and the dimensionless stiffening parameter of the $\ell-$th $(\ell \in\{\mathrm{d}, \mathrm{e}\})$ layer, respectively, $\epsilon$ is the permittivity of the DE layer, which is independent on the deformation of the solid.

The Gent models can well capture the strain-stiffening effect of polymers. Generally, materials with larger $G^\ell$ exhibit better extensibility. In particular, the Gent model reduces to the neo-Hookean model when $G^\ell \rightarrow \infty$, corresponding to materials with unlimited extensibility. \red{Throughout this study, we set $G^{\mathrm d}=G^{\mathrm e}=46.3$, a value reported for Silicone CF19-2186 and also adopted in previous studies of dielectric--elastic bilayers \cite{ShmuelPernas_2016,Su_2020_bending}. By assigning the same Gent parameter to both layers, we focus on the effects of coating thickness and shear-modulus contrast without introducing an additional difference in limiting extensibility.}

For convenience and some generality, we introduce the following dimensionless measures of the wavenumber, elastic parameters and electric field,
\begin{equation}
	\begin{array}{llll}
		\bar{V}=\frac{V}{R_m-R_i} \sqrt{\frac{\epsilon}{\mu^\mathrm{d}}}, & \bar{W}^\ell=\frac{W^\ell}{\mu^{\mathrm{d}}},                   & \bar{P}=\frac{P}{\mu^{\mathrm{d}}}, &                                                         \\
		\bar{F}=\frac{F}{\pi \mu^{\mathrm{d}}\left(R_o^2-R_i^2\right)},   & \bar{\tau}_{r r}^\ell=\frac{\tau_{r r}^\ell}{\mu^{\mathrm{d}}}, & \bar{k}=k\left(R_o-R_i\right),      & \bar{E}_r=E_r \sqrt{\frac{\epsilon}{\mu^{\mathrm{d}}}}.
	\end{array}
\end{equation}

Substituting Eq. \eqref{energies} into Eq. \eqref{bc-deformation} yields
\begin{equation}\label{governing-static-gent}
	\bar{V}=\frac{\lambda_m \ln \bar{r}_m}{1-t^\text d} \sqrt{\frac{2}{1-\bar{r}_m^2}\left[\bar{P}-f^\text d\left(\lambda_m\right)-f^\text e\left(\lambda_o\right)\right]},
\end{equation}
where $\bar{r}_m=r_m/r_i$, and
\begin{equation}\begin{array}{l}
		f^\mathrm{e}(\lambda)=\int_{\lambda_m}^\lambda \frac{\partial \bar{W}^\mathrm{e}}{\partial \lambda} \frac{1}{1-\lambda_z \lambda^2} \mathrm{~d} \lambda \\
		=\frac{\bar{\mu} G^\mathrm{e}}{4}\left\{4 \ln \frac{\lambda}{\lambda_m}-\left[\frac{\sqrt{\left(\eta^\mathrm{e}\right)^2-4}}{2+\eta^\mathrm{e}}+1\right] \ln \frac{2 \lambda^2 \lambda_z+\eta^\mathrm{e}-\sqrt{\left(\eta^\mathrm{e}\right)^2-4}}{2 \lambda_m^2 \lambda_z+\eta^\mathrm{e}-\sqrt{\left(\eta^\mathrm{e}\right)^2-4}}+\left[\frac{\sqrt{\left(\eta^\mathrm{e}\right)^2-4}}{2+\eta^\mathrm{e}}-1\right] \ln \frac{2 \lambda^2 \lambda_z+\eta^\mathrm{e}+\sqrt{\left(\eta^\mathrm{e}\right)^2-4}}{2 \lambda_m^2 \lambda_z+\eta^\mathrm{e}+\sqrt{\left(\eta^\mathrm{e}\right)^2-4}}\right\},
	\end{array}\end{equation}
\begin{equation}\begin{array}{l}
		f^\mathrm{d}(\lambda) \\
		=\frac{G^\mathrm{d}}{4}\left\{4 \ln \frac{\lambda}{\lambda_i}-\left[\frac{\sqrt{\left(\eta^\mathrm{d}\right)^2-4}}{2+\eta^\mathrm{d}}+1\right] \ln \frac{2 \lambda^2 \lambda_z+\eta^\mathrm{d}-\sqrt{\left(\eta^\mathrm{d}\right)^2-4}}{2 \lambda_i^2 \lambda_z+\eta^\mathrm{d}-\sqrt{\left(\eta^\mathrm{d}\right)^2-4}}+\left[\frac{\sqrt{\left(\eta^\mathrm{d}\right)^2-4}}{2+\eta^\mathrm{d}}-1\right] \ln \frac{2 \lambda^2 \lambda_z+\eta^\mathrm{d}+\sqrt{\left(\eta^\mathrm{d}\right)^2-4}}{2 \lambda_i^2 \lambda_z+\eta^\mathrm{d}+\sqrt{\left(\eta^\mathrm{d}\right)^2-4}}\right\},
	\end{array}\end{equation}
with  $\eta^\mathrm{d}=\lambda_z\left(\lambda_z^2-G^\mathrm{d}-3\right)$, and $\eta^\mathrm{e}=\lambda_z\left(\lambda_z^2-G^\mathrm{e}-3\right)$.

The stretches $\lambda_i$, $\lambda_m$ and $\lambda_o$ can be solved from Eqs. \eqref{stretch-relationships} and \eqref{governing-static-gent} once the loads $V, P$ and the material and structural parameters $t^\ell$, $\mu^\ell$ and $G^\ell$ are given, with $\ell\in\{\mathrm{d},\mathrm{e}\}$.

From Eq. \eqref{ridial-stress}, the radial stresses of the DE and elastic layers in the Gent tube can be obtained as
\begin{equation}
	\bar{\tau}_{r r}^\text d=f^\text d(\lambda)+\frac{\lambda_m^2}{\lambda_i^2 \left(t_\mathrm{d}\right)^2-\lambda_m^2} \frac{\lambda_i^2-\lambda^2}{\left(1-\lambda_z \lambda_i^2\right) \lambda^2}\left[\bar{P}-f^\text d\left(\lambda_m\right)-f^\text e\left(\lambda_o\right)\right]-\bar{P}, \qquad \bar{\tau}_{r r}^\text e=f^\text e(\lambda)-f^\text e\left(\lambda_o\right).
\end{equation}

\subsubsection{Loading methods}
In the following study, we investigate three different loading methods to activate the layered tube:
\begin{itemize}
	\item Method I: \emph{Force tuning}. The material is subject to a fixed radial voltage $V$ and a fixed internal pressure $P$, while experiencing a varying axial force $F$ in the axial direction.
	\item Method II: \emph{Voltage tuning}. The material is subject to a fixed axial constraint $\lambda_z$ and a fixed internal pressure $P$, while experiencing a varying radial voltage $V$.
	\item Method III: \emph{Pressure tuning}. The material is subject to a fixed axial constraint $\lambda_z$ and a fixed radial voltage $V$, while experiencing a varying internal pressure $P$.
\end{itemize}

\subsection{Numerical results for large deformation and linearized instability}
In all numerical calculations, unless otherwise specified, we use the following parameters:
\begin{equation}
	\bar{\mu}=\frac{\mu^\text e}{\mu^\text d}=5, \quad t^\text d=\frac{R_i}{R_m}=0.8, \quad G^{\mathrm{d}}=G^{\mathrm{e}}=46.3 .
\end{equation}
For each actuation scenario, we first analyze the nonlinear response of the material, followed by an investigation of the instability behavior.
\subsubsection{Case I: Force tuning}
\begin{figure}
	\centering
	\includegraphics[width=1\textwidth]{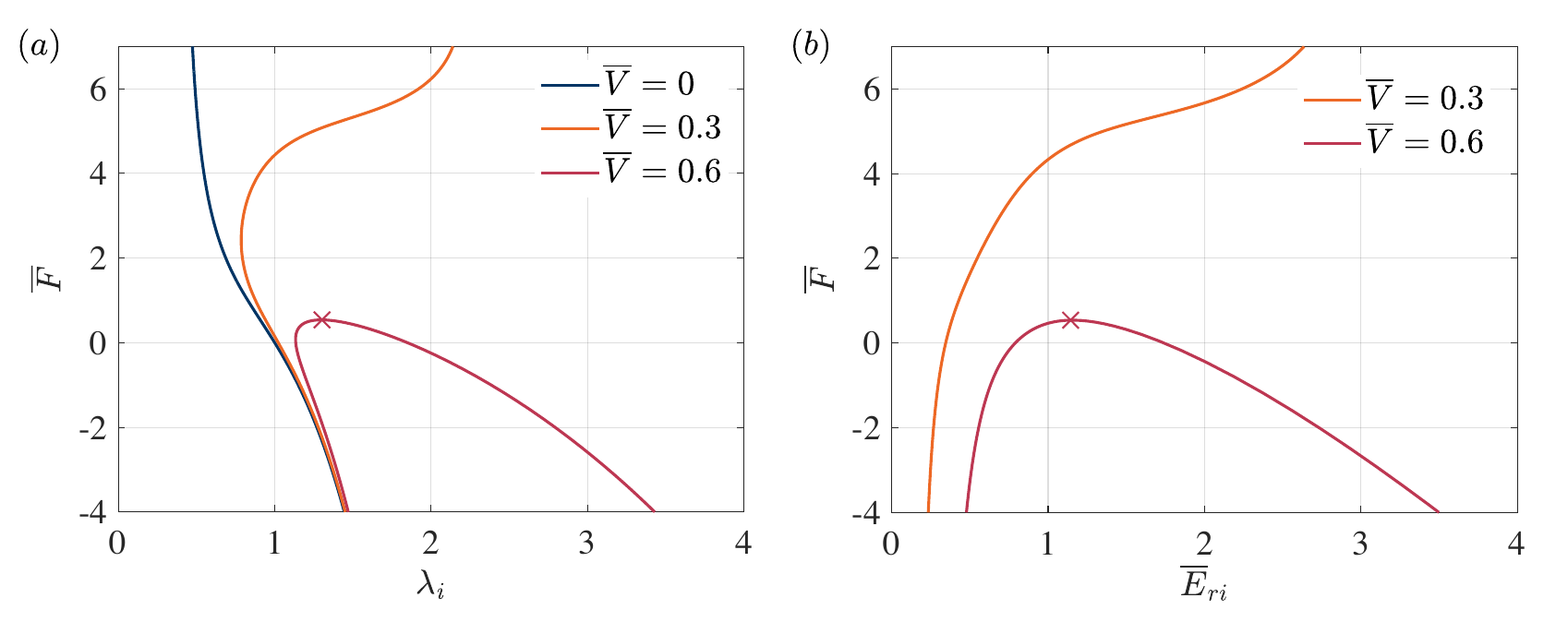}
	\caption{Effect of the applied voltage $\bar V$ on the nonlinear responses of a Gent DE tube: (a) the inner circumferential stretch $\lambda_i$ and (b) the inner true electric field $\bar E_{ri}$ versus the axial force $\bar F$. The symbol $\times$ represents the critical point for snap-through instability}.
	\label{fig:caseI-singlelayer}
\end{figure}
We first consider the deformation problem of a single-layer DE tube subject to a varying axial force $\bar F$ and a fixed radial voltage $\bar V=0, 0.3, 0.6$, with the results presented in Figure \ref{fig:caseI-singlelayer}. In Figure \ref{fig:caseI-singlelayer}$a$, the horizontal axis represents the circumferential stretch $\lambda_i$ of the material on the inner surface $r=r_i$, and the vertical axis represents the axial force $\bar F$.
It can be observed that for a purely elastic tube ($\bar V=0$), the length of the structure increases as the axial force increases, accompanied by a decrease in circumferential stretch $\lambda_i$.
When the structure is subject to a relatively small voltage (e.g., $\bar V=0.3$), $\lambda_i$ first decreases and then conversely increases as $\bar F$ increases.
However when the voltage continues to increase to a certain value (e.g., $\bar V=0.6$), the situation is quite different: Initially, as $\bar F$ increases, $\lambda_i$ first decreases and then increases, but a snap-through phenomenon occurs when $\bar F$ reaches a certain value. These phenomena are caused by the competitive mechanism between the axial force and the radial electric field, which works as follows: In the case of the sole action of axial $\bar F$, the increase in $\bar F$ causes $\lambda_i$ to decrease; however, when only radial voltage $\bar V$ is applied, we know that the application of voltage causes $\lambda_i$ to increase. When axial force and radial voltage act simultaneously, there is competition between the two.
Initially, as $\bar F$ increases, the electric field increases slowly. At this point, the axial force $\bar F$ plays a dominant role, thus $\lambda_i$ decreases. But when $\bar F$ increases to a certain value, the increase in $\bar F$ causes the electric field to increase rapidly (as shown in Figure 2b). At this time, the electric field plays a dominant role, thus $\lambda_i$ increases instead. We see that when the electric field reaches a certain value, the dielectric material undergoes a snap-through deformation process (marked by the symbol $\times$ in Figure \ref{fig:caseI-singlelayer}). At this point, a small external disturbance can cause a dramatic increase in the deformation.
\begin{figure}[t!]
	\centering
	\includegraphics[width=1\textwidth]{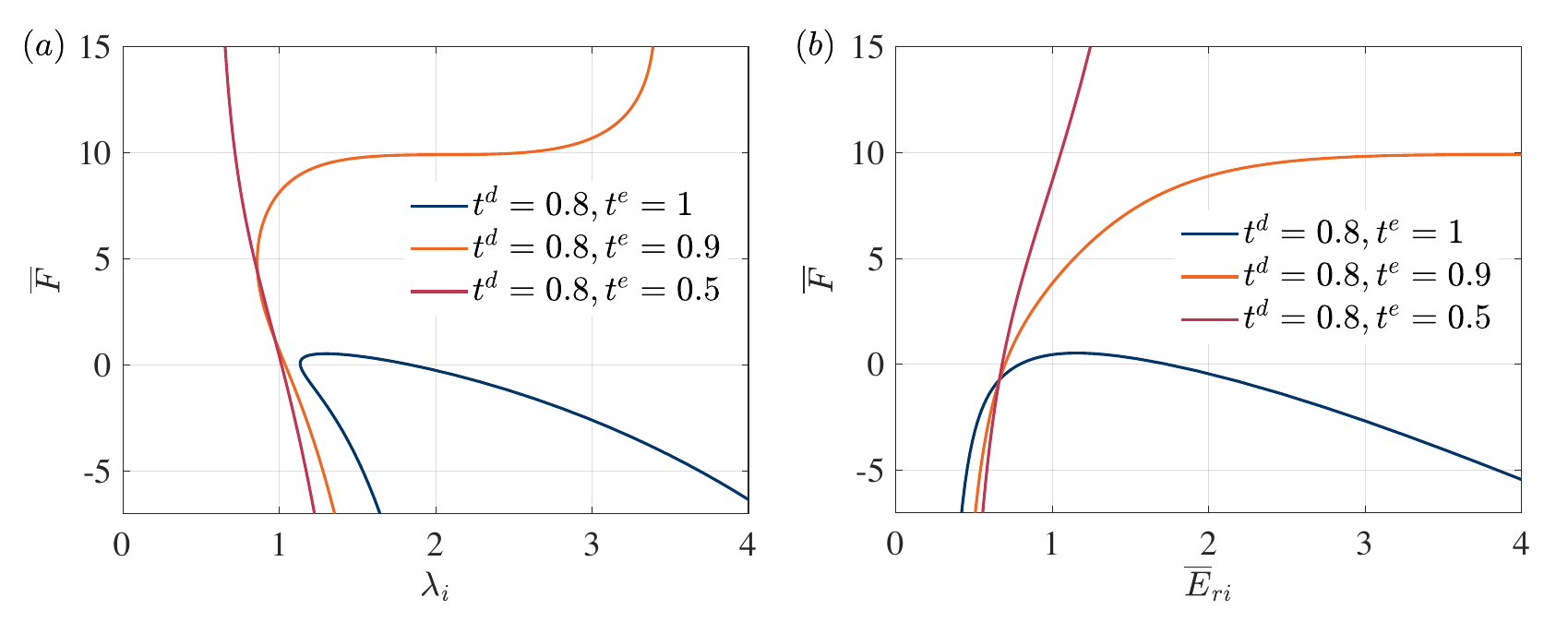}
	\caption{Effect of the existence of the elastic layer on the nonlinear responses of a Gent DE-elastomeric tube: (a) the inner circumferential stretch $\lambda_i$ and (b) the inner true electric field $\bar E_{ri}$ versus the axial force $\bar F$.}
	\label{fig:caseI-layered}
\end{figure}

Next, we examine the impact of wrapping an elastic layer around the DE tube on the nonlinear response of the structure, as illustrated in Figure \ref{fig:caseI-layered}. Here we consider the case with $\bar V=0.6$ and $\bar P=0$. For comparative purposes, we have also presented the results of the single-layer DE tube with $t^\text e=1$ (depicted by the blue curve). For $t^{\mathrm e}=1$, the low-stretch branch reproduces the
$\bar V=0.6$ single-layer response in
Figure~\ref{fig:caseI-singlelayer}(a), including its force limit point.
With a passive layer of thickness ratio $t^{\mathrm e}=0.9$,
$\lambda_i$ initially decreases and subsequently increases as
$\bar F$ grows, while the force continues to rise over the range shown.
For $t^{\mathrm e}=0.5$, $\lambda_i$ decreases throughout the plotted
range. The coating thus removes the force limit point within this range
and changes the radial response to axial loading.

\begin{figure}[t!]
	\centering
	\includegraphics[width=1\textwidth]{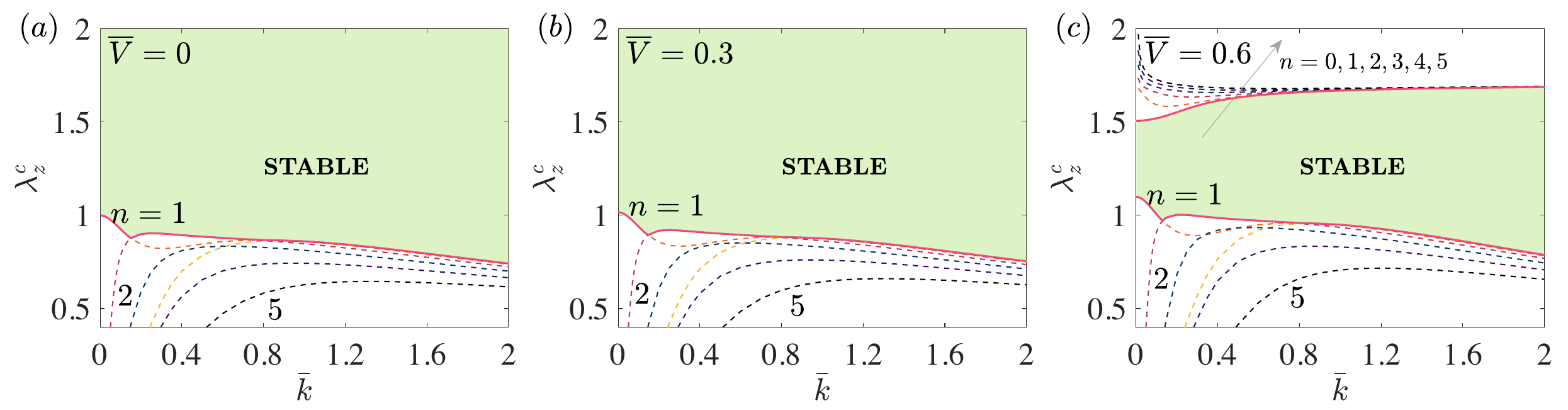}
	\caption{Plots of the critical axial stretch $\lambda_z^c$ versus the dimensionless axial wave number $\bar k$ for a single-layer DE tube with $t^\text d=0.8$ subject to (a) $\bar V=0$, (b) $\bar V=0.3$ and (c) $\bar V=0.6$. The dashed curves represent the mode branches for $n=0$ (yellow), $n=1$ (orange), $n=2$ (red), $n=3$ (blue), $n=4$ (purple), and $n=5$ (black). The bold pink solid curve denotes the envelope of these mode branches, representing the critical mode at the onset of material instability. The green section indicates that the structure in this part is in a stable state.}
	\label{fig:caseI-singlelayer-buckling}
\end{figure}

Next, we consider the structural instability that may be caused by excessive deformation. Figure \ref{fig:caseI-singlelayer-buckling} displays the dispersion curves of buckling instability of a single-layer DE tube, with the non-dimensional wavenumber on the horizontal axis and the critical axial stretch on the vertical axis. It can be seen that for an unstable structure, the critical stretch for buckling varies across different modes. In the diagram, the actual first occurring instability curve is represented by a bold pink line. For the purely elastic case ($\bar V=0$), the structure requires a certain level of compression to become unstable. When a small voltage is applied (e.g., $\bar V=0.3$), the actual instability curve of the structure shifts slightly above the purely elastic result, indicating that the application of voltage makes the structure unstable and more prone to instability. However, it is important to note that at this stage, the structure still only has one mode of compression instability. However, when a larger voltage is applied (e.g., $\bar V=0.6$), besides the compression instability mode, a tension instability mode also exists. It is worth noting that when the tension instability mode occurs, the $n=0$ mode always appears first, which is different from the compression instability. In summary, the application of voltage narrows the stable region of the structure and increases the risk of tension instability.

\begin{figure}
	\centering
	\includegraphics[width=1\textwidth]{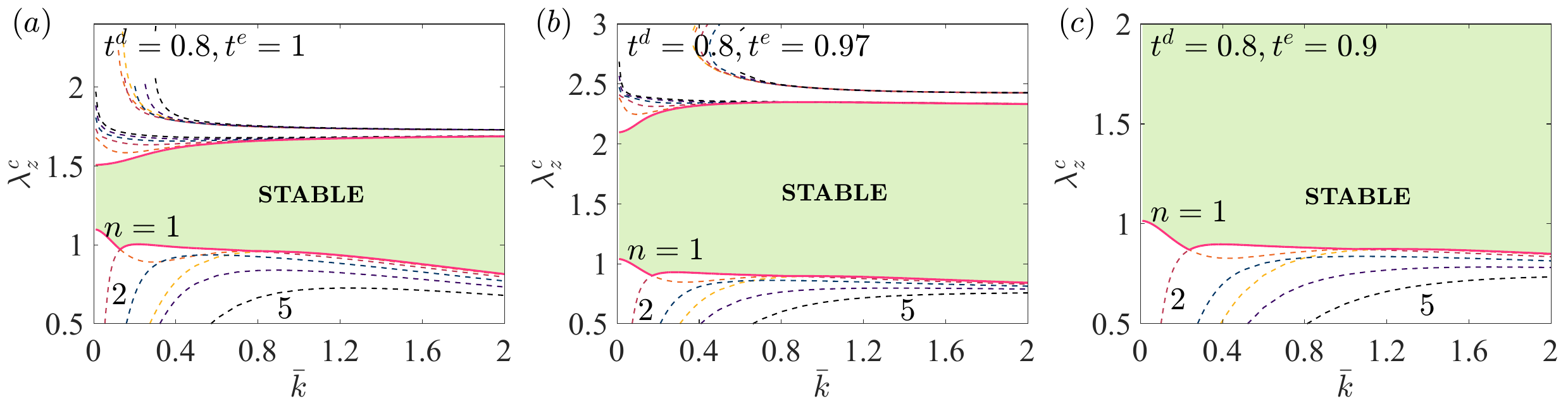}
	\caption{Plots of the critical axial stretch $\lambda_z^c$ versus the dimensionless axial wave number $\bar k$ for DE-elastomeric tubes with $t^\text d=0.8$ and (a) $t^\text e=1$, (b) $t^\text e=0.97$ and (c) $t^\text e=0.9$, subject to a radial voltage $\bar V=0.6$.}
	\label{fig:caseI-2layers-buckling}
\end{figure}

In Figure \ref{fig:caseI-2layers-buckling}, we examine the influence of the presence of an elastic layer on the stability of the tube. As can be seen, for a single-layer DE tube (Figure \ref{fig:caseI-2layers-buckling}$a$) with applied voltage $\bar V=0.6$, its stable region is relatively small, and the material is at risk of experiencing tension instability. Wrapping a thin elastic layer around the DE material (Figure \ref{fig:caseI-2layers-buckling}$b$) can broaden the stable region of the structure, but there is still a risk of tension instability, which limits the application scenarios of the structure. However, when the thickness of the wrapped elastic layer reaches a certain value (Figure \ref{fig:caseI-2layers-buckling}$c$), not only is the stable region of the structure broadened, but tension instability is also avoided. Therefore, for DE devices that require stable deformation, it may be considered to wrap an elastic layer of sufficient thickness around their outer surface to enhance their stability.

From the analysis of large deformations and stabilities above, it can be seen that wrapping a certain thickness of elastic layer around the dielectric tube can broaden the material's stable region, while also avoiding snap-through and tension instability, thereby achieving a stable and controllable actuation of the material.

\red{To quantify the combined effects of coating stiffness and thickness, Figure~\ref{fig:tensile-phase-map} maps the tensile-instability region in the $(\bar\mu,t^{\mathrm e})$ plane at $\bar V=0.6$, $\bar P=0$, $t^{\mathrm d}=0.8$, and $G^{\mathrm d}=G^{\mathrm e}=46.3$. For this map, tensile instability is identified by the existence of an axisymmetric mode ($n=0$) in the zero-wavenumber limit ($\bar k\to0$) on the tensile branch $\lambda_z>1$.
	\blue{The map is obtained from the cylindrical base solution: for each $(\bar\mu,t^{\mathrm e})$, radial equilibrium is solved as $\lambda_z$ varies at fixed $\bar V$ and $\bar P$. The neutral points satisfy $\mathrm d\bar F/\mathrm d\lambda_z=0$, and the boundary where two such points merge satisfies $\mathrm d\bar F/\mathrm d\lambda_z=\mathrm d^2\bar F/\mathrm d\lambda_z^2=0$. Both derivatives are evaluated along the equilibrium branch, with the radial deformation recalculated at each axial stretch.}
	It can be seen that the critical stiffness ratio increases with $t^{\mathrm e}$, from approximately $0.7$ at $t^{\mathrm e}=0.5$ to $2.3$ at $t^{\mathrm e}=0.8$ and $5$ at $t^{\mathrm e}=0.9$, with the instability suppressed on the higher-stiffness side of the boundary. Correspondingly, increasing $\bar\mu$ from $5$ to $10$ shifts the critical thickness parameter from $t^{\mathrm e}\simeq0.9$ to $t^{\mathrm e}\simeq0.95$. These results show that a stiffer passive layer requires a smaller coating thickness to suppress the tensile instability considered here, providing a quantitative basis for selecting the coating thickness and stiffness together.

	\begin{figure}[t!]
		\centering
		\includegraphics[width=0.76\textwidth]{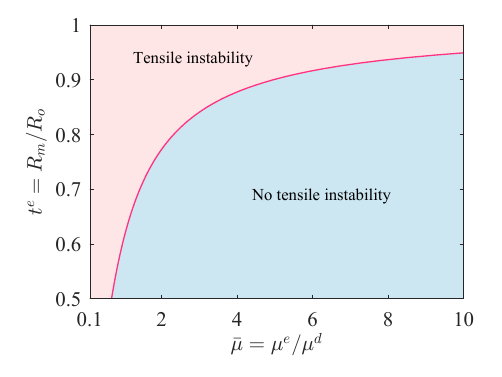}
		\caption{Tensile-instability map in the stiffness-ratio--thickness plane at $\bar V=0.6$, $\bar P=0$, $t^{\mathrm d}=0.8$, and $G^{\mathrm d}=G^{\mathrm e}=46.3$. The pale-red and pale-blue regions indicate the presence and absence, respectively, of an axisymmetric tensile bifurcation in the zero-wavenumber limit.}
		\label{fig:tensile-phase-map}
	\end{figure}

	The results also allow a qualitative comparison between structural instability and snap-through. At the prescribed dimensionless voltage of $\bar V=0.6$, the single-layer tube exhibits a force limit point associated with snap-through in Figure~\ref{fig:caseI-singlelayer}, whereas the coated tubes in Figure~\ref{fig:caseI-layered} show no such limit point over the plotted range. Meanwhile, Figure~\ref{fig:caseI-2layers-buckling} shows that a sufficiently thick passive coating suppresses the tensile instability identified by the bifurcation analysis. Thus, the coating can improve both the equilibrium response and resistance to structural instability for the cases considered. These improvements do not, however, guarantee protection against dielectric breakdown, which must be assessed by comparing the maximum local electric field with the breakdown strength of the dielectric under the relevant deformation conditions. Indeed, snap-through and electrical breakdown are distinct limitations, and an appropriate deformation path can permit snap-through without breakdown \cite{Li_2013}. For applications requiring smooth and stable actuation, coating thickness and stiffness should therefore be selected to avoid the relevant mechanical instabilities while maintaining the local electric field below the breakdown limit. Increasing the actuation voltage to compensate for the restraint imposed by the coating must also be assessed against this electrical constraint.
}

\subsubsection{Case II: Voltage tuning}
\begin{figure}[t!]
	\centering
	\includegraphics[width=1\textwidth]{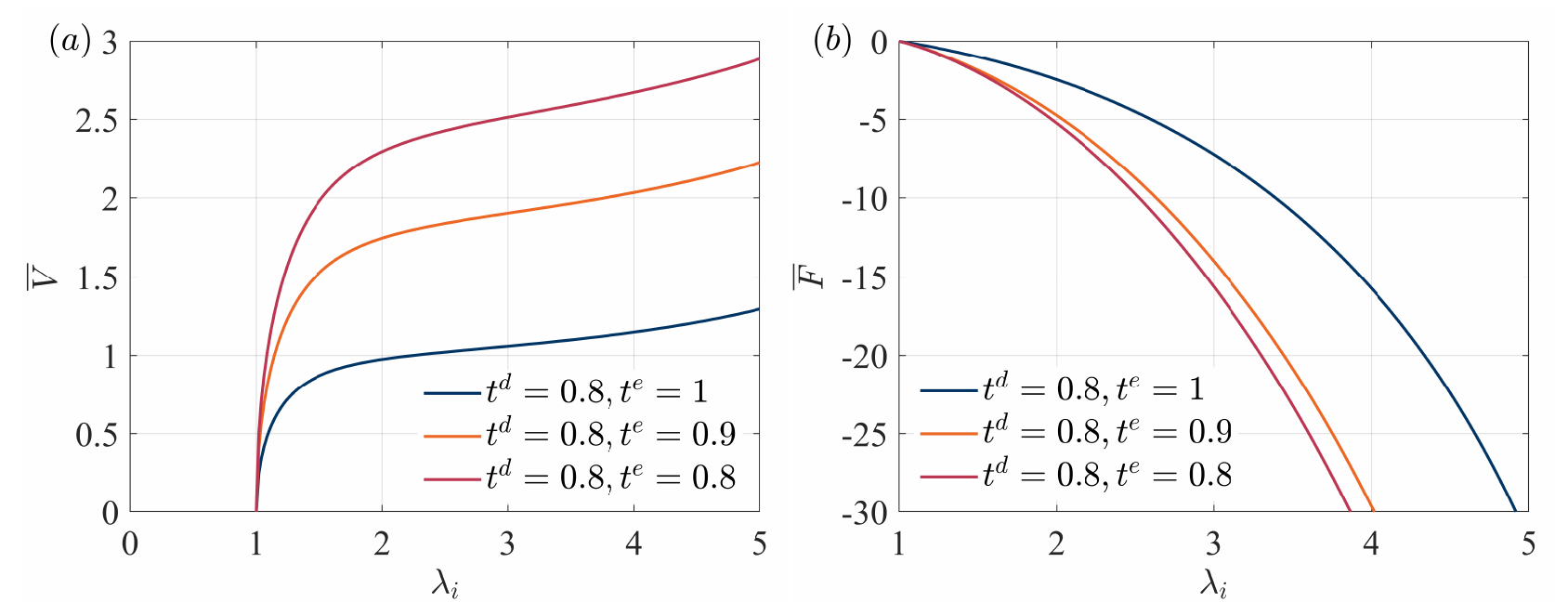}
	\caption{Plots of (a) the applied voltage $\bar V$ and (b) the axial force $\bar F$ versus the inner circumferential stretch $\lambda_i$ for layered DE tubes with $t^\text d=0.8,\ \lambda_z=1$, $t^\text e=1,\ 0.9,\ 0.8$ and $\bar P=0$.
	}.
	\label{fig:caseII-deformation}
\end{figure}

Figure \ref{fig:caseII-deformation} illustrates the nonlinear response of DE-elastomeric tubes with different thickness ratios of elastic layer under voltage actuation. In the calculations, we consider tubes with fixed parameters $\lambda_z=1,\ \bar P= 0, t^\text d=0.8$, and varying parameter $t^\text e$.  The left and right panels show the $\bar V-\lambda_i$ and $\bar F-\lambda_i$ curves, respectively. It can be seen that for each tube, the inner circumferential stretch $\lambda_i$ of the structure increases as the applied voltage increases. As the thickness of the elastic layer increases (here $t^\text e$ varies from 1 to 0.9 and 0.8), a larger voltage is required to induce the same deformation in the structure. Throughout the loading process, $\bar F$ remains negative, implying that the material in the natural state will elongate in both the circumferential and axial directions when a voltage is applied. However, since we have fixed $\lambda_z=1$ to constrain the axial deformation in this study, a compressive axial constraint force $\bar F < 0$ needs to be applied at both ends of the tube to maintain the deformation. Increasing the thickness of the elastic layer results in a larger axial constraint force being required.
\begin{figure}
	\centering
	\includegraphics[width=0.8\textwidth]{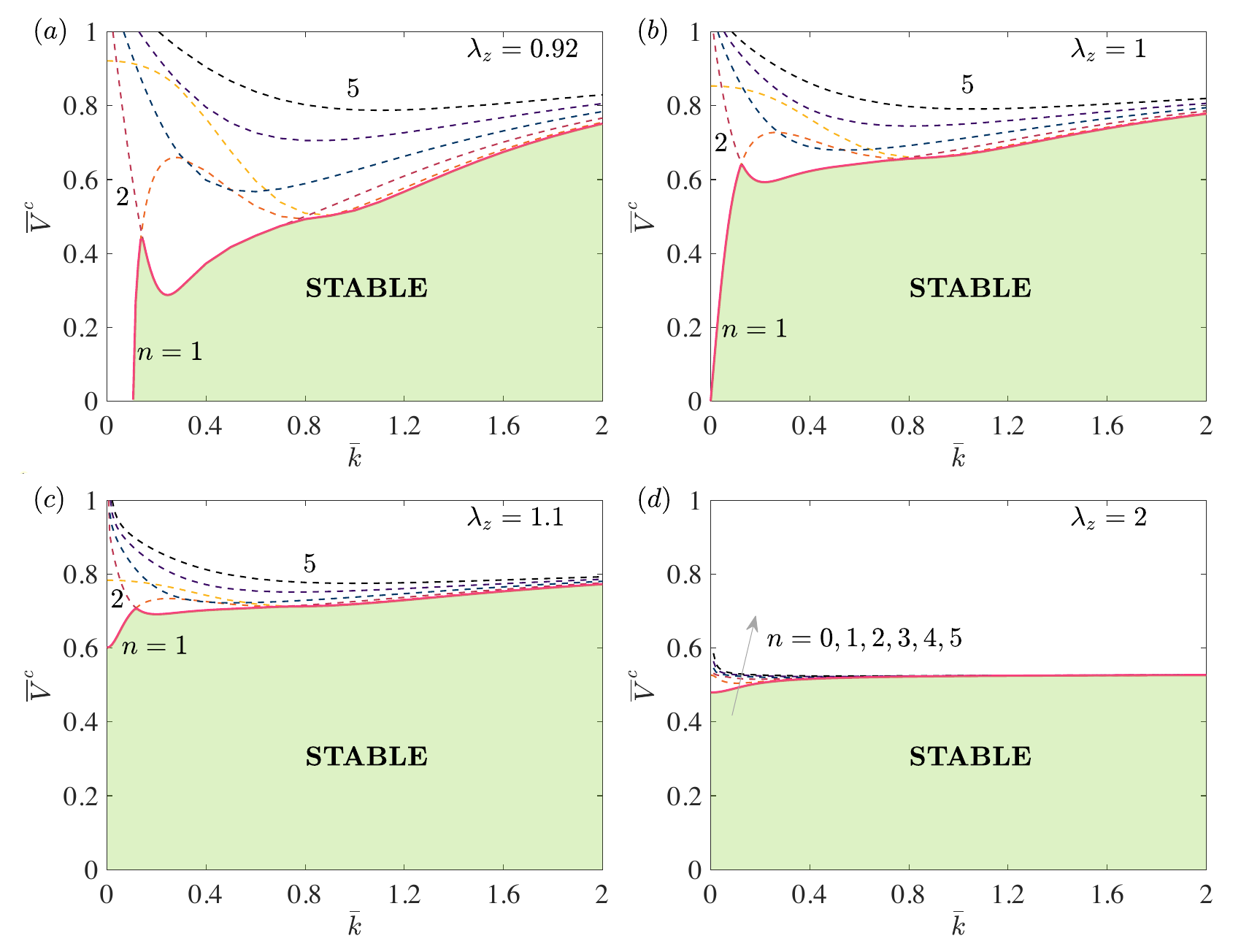}
	\caption{Plots of the critical radial voltage $\bar V^c$ versus the dimensionless axial wave number $\bar k$ for single-layer DE tubes with $t^\text d=0.8$, subject to $ \bar P=0$ and (a) $\lambda_z=0.92$, (b) $\lambda_z=1$ and (c) $\lambda_z=1.1$ and (d) $\lambda_z=2$.}
	\label{fig:caseII-singlelayer-buckling}
\end{figure}
\begin{figure}
	\centering
	\includegraphics[width=1\textwidth]{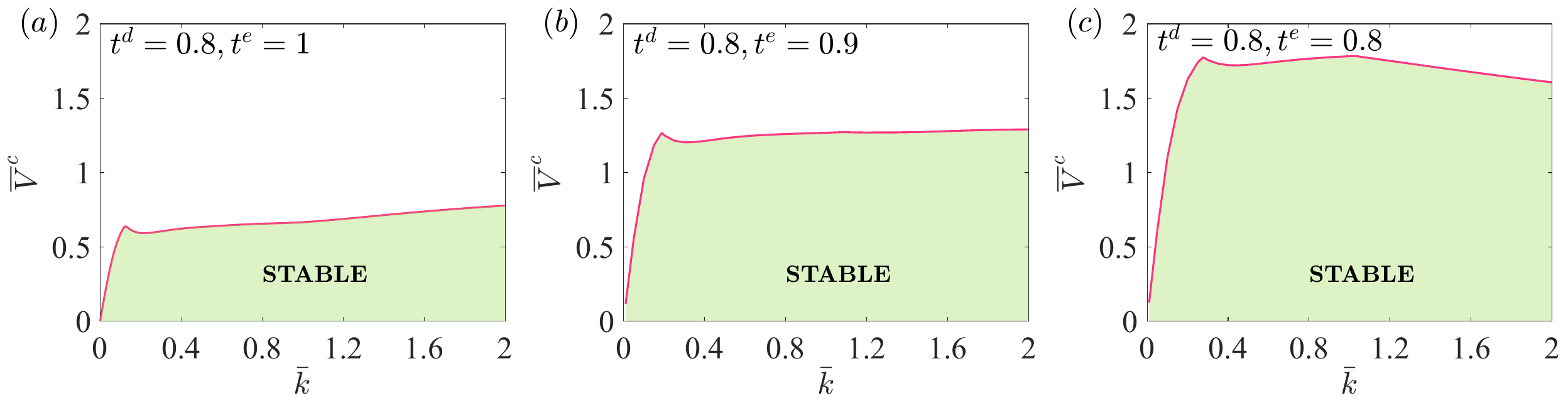}
	\caption{\blue{Plots of the critical radial voltage $\bar V^c$ versus the dimensionless axial wave number $\bar k$ for DE-elastomeric tubes with $t^\text d=0.8$ and (a) $t^\text e=1$, (b) $t^\text e=0.9$ and (c) $t^\text e=0.8$, subject to $\bar P=0$ and $\lambda_z=1$. Here only the pink bold curve representing the marginal stability curve is presented.}}
	\label{fig:caseII-layered-buckling}
\end{figure}

Next, we investigate the instability of the structure under extreme loading conditions. Figure \ref{fig:caseII-singlelayer-buckling} examines the stability of a voltage-actuated single-layer DE tube with $t_\text d = 0.8$, subject to varying axial constraint $\lambda_z = (0.92,\ 1,\ 1.1,\ 2)$. First, we consider the case of $\lambda_z = 1$ (\ref{fig:caseII-singlelayer-buckling}$b$). In this case, as indicated by the results in Figure \ref{fig:caseII-deformation}, the application of a radial voltage induces axial compression in the material. As the voltage increases, the axial compressive stress gradually increases, and when it reaches a certain critical value, the material becomes unstable. For the long-wavelength ($\bar k \to 0$), the material cannot withstand any compressive stress, leading to instability in the $n = 1$ mode even with a very small applied voltage. As the thickness of the structure increases, it can withstand a certain amount of compressive stress and correspondingly a certain radial voltage. However, it is not necessarily true that larger thickness allows for higher voltage tolerance; this depends on the critical instability mode. For slender structures (relatively small $\bar k$), applying an axial compression ($\lambda_z < 1$) can cause the structure to become unstable or even lose stability (\ref{fig:caseII-singlelayer-buckling}$a$). Conversely, applying an axial tension ($\lambda_z>1$) can make the structure more stable (Figures \ref{fig:caseII-singlelayer-buckling}$c$ and \ref{fig:caseII-singlelayer-buckling}$d$). It is noteworthy that for sufficiently large pre-stretch (Figure \ref{fig:caseII-singlelayer-buckling}$d$), the material only exhibits the $n=0$ mode instability, while other modes of instability are suppressed. In addition, the allowable voltage tolerance in  Figure \ref{fig:caseII-singlelayer-buckling}$d$ is lower than that in Figure \ref{fig:caseII-singlelayer-buckling}$c$. This is because a larger axial pre-stretch leads to more pronounced thickness reduction, which in turn significantly increases the radial electric field and thereby enhances the effect of the voltage. Therefore, if pre-stretch is used to improve stability, increasing the axial stretch does not necessarily lead to a better effect.

In Figure \ref{fig:caseII-layered-buckling}, we investigate the impact of the elastic layer on the stability of the structure. It can be observed that as the thickness of the elastic layer increases, the critical voltage required for the structure to become unstable also increases, indicating that a thick elastic layer outside the DE tube can enhance the stability of the structure.
\subsubsection{Case III: Pressure tuning}
\begin{figure}
	\centering
	\includegraphics[width=1\textwidth]{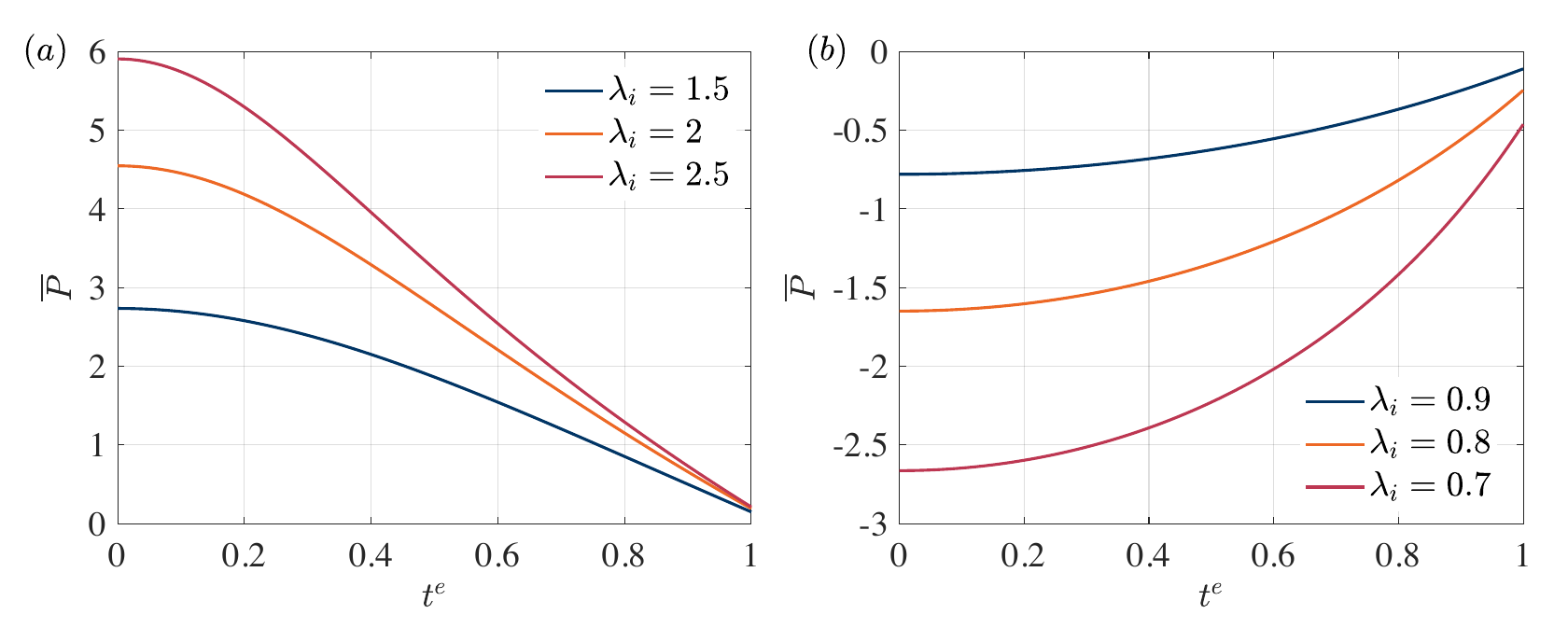}
	\caption{Plots of $\bar P$ versus the thickness ratio of the elastic layer $t^\text e$ for DE-elastomeric tubes with $t^\text d=0.8,\ \bar  V=0.3$, and the axial constraint (a) $\lambda_z=1.5$, (b) $\lambda_z=0.8$.
	}.
	\label{fig:caseIII-deformation}
\end{figure}

Here, we examine another actuation method: internal pressure actuation, where we fix the applied voltage at $\bar V=0.3$, the axial prestretch at $\lambda_z = 0.8,1.5$, and the DE layer thickness ratio at $t^\text d = 0.8$, and study the deformation of the structure under applied internal pressure. Figure \ref{fig:caseIII-deformation} shows the internal pressure required for the solid to achieve a certain fixed deformation value for different elastic layer thicknesses. Both inflation ($\lambda_i = 1.5, 2, 2.5$) and shrinkage deformations ($\lambda_i = 0.7, 0.8, 0.9$) of the tube are considered. It can be observed that for the structure to expand and shrink, positive $\bar P > 0$ and negative $\bar P < 0$ internal pressures need to be applied, respectively. As the thickness of the elastic layer increases, a larger external force is required, which is true for both inflation and shrink scenarios.

\begin{figure}[t!]
	\centering
	\includegraphics[width=1\textwidth]{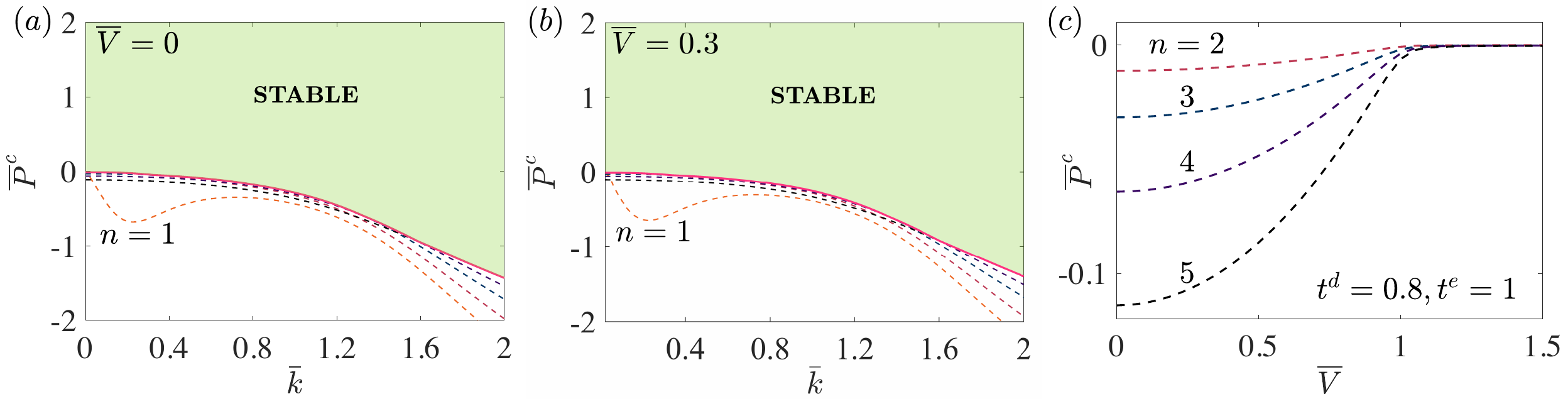}
	\caption{Plots of the critical internal pressure $\bar{P}^c$ versus the dimensionless axial wave number $\bar{k}$ for single-layer DE tubes with $t^\text d = 0.8$ and subject to $\lambda_z = 1$ and (a) $\bar{V} = 0$, (b) $\bar{V} = 0.3$. (c) Effect of voltage on $\bar{P}^c$ at $\bar{k} = 0$ for different modes.}
	\label{fig:caseIII-singlelayer-buckling}
\end{figure}

\begin{figure}[t!]
	\centering
	\includegraphics[width=\textwidth]{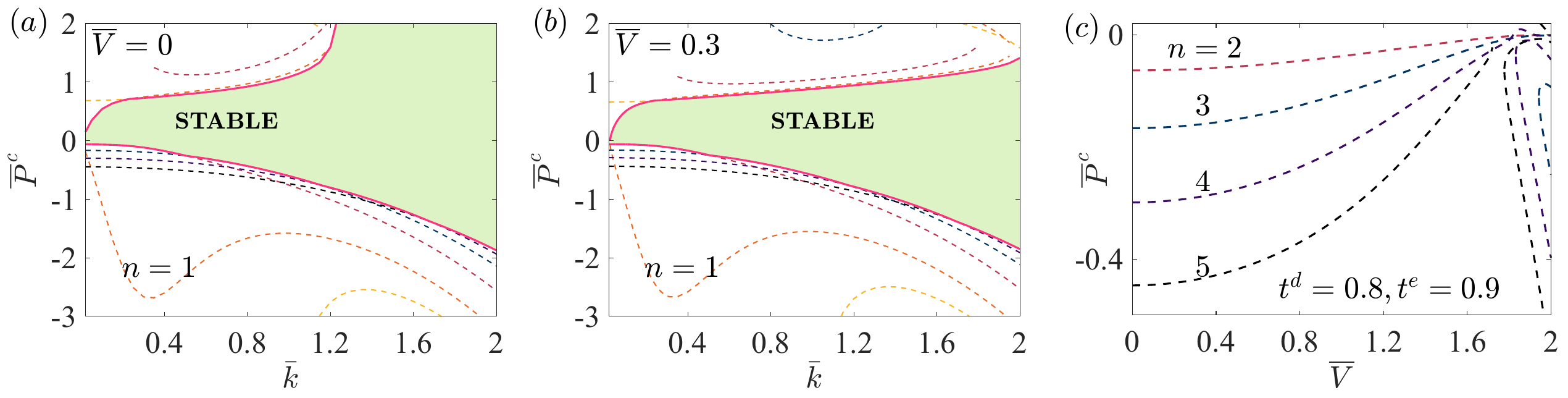}
	\caption{\blue{Plots of the critical internal pressure $\bar{P}^c$ versus the dimensionless axial wave number $\bar{k}$ for DE-elastomeric tubes with $t^\text d=0.8$ and $t^\text e=0.9$, subject to $\lambda_z = 1$ and (a) $\bar{V} = 0$, (b) $\bar{V} = 0.3$. (c) Effect of voltage on $\bar{P}^c$ at $\bar{k} = 0$ for different modes.}}
	\label{fig:caseIII-layered-buckling-te09}
\end{figure}
\begin{figure}[t!]
	\centering
	\includegraphics[width=\textwidth]{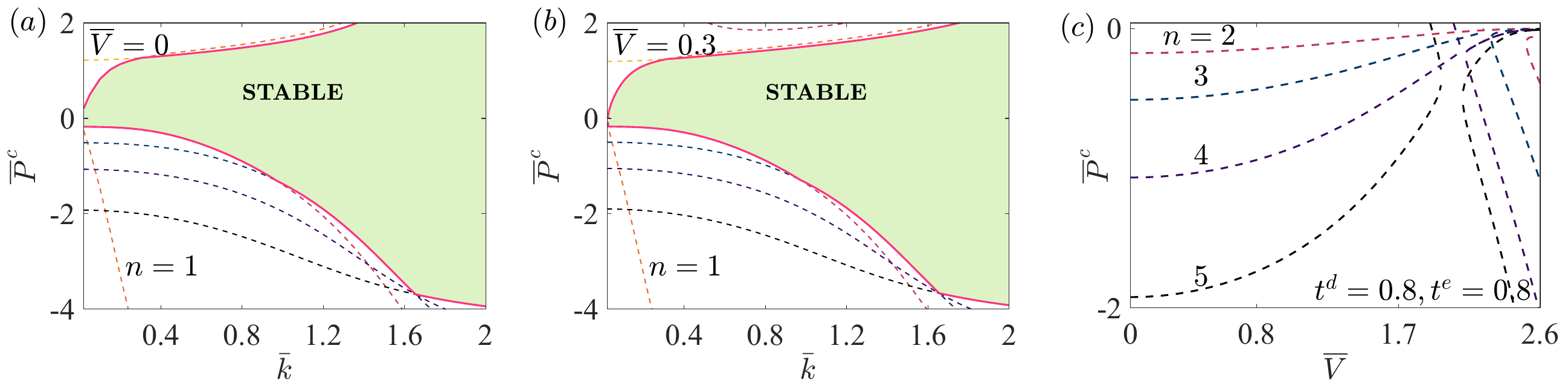}
	\caption{Plots of the critical internal pressure $\bar{P}^c$ versus the dimensionless axial wave number $\bar{k}$ for DE-elastomeric tubes with $t^\text d=0.8$ and $t^\text e=0.8$, subject to $\lambda_z = 1$ and (a) $\bar{V} = 0$, (b) $\bar{V} = 0.3$. (c) Effect of voltage on $\bar{P}^c$ at $\bar{k} = 0$ for different modes.}
	\label{fig:caseIII-layered-buckling-te08}
\end{figure}

Next, we investigate the stability of the structure under internal pressure actuation. Figure \ref{fig:caseIII-singlelayer-buckling}~(a) illustrates the stability of a purely elastic tube at $\bar{V} = 0$. It shows that when the structure is subjected to critical compression ($\bar{P} < 0$), buckling instability occurs. In the membrane limit ($\bar k=0$), the $n=2$ mode appears first; as $\bar k$ increases, the critical mode changes accordingly. As shown in \blue{Figure 11~(b)}, when a small voltage is applied, although the change in the marginal stability curve relative to the purely elastic case is not significant, a careful comparison of the data reveals that the applied voltage slightly raises the marginal stability curve, indicating a reduction in structural stability. Since the case $\bar k=0$ is of particular interest in this scenario, the effect of voltage on the critical pressure associated with different mode branches at $\bar k=0$ is illustrated in Figure \ref{fig:caseIII-singlelayer-buckling}~(c). The critical pressure decreases with increasing voltage, particularly for higher modes such as $n=4$ and $n=5$, where $\bar{P}^c$ varies rapidly with $\bar{V}$. Moreover, when $\bar{V}>1$, the critical pressures of all modes remain at relatively low values. This indicates that, under pressure actuation, the influence of high voltage on structural instability must still be taken into account.

Figure \ref{fig:caseIII-layered-buckling-te09} and Figure \ref{fig:caseIII-layered-buckling-te08} present the results for DE-elastomeric tubes, with $t^\text e=0.9$ in Figure \ref{fig:caseIII-layered-buckling-te09} and $t^\text e=0.8$ in Figure \ref{fig:caseIII-layered-buckling-te08}. By comparison with the results of the single-layer tube in Figure \ref{fig:caseIII-singlelayer-buckling}, it can be seen that wrapping the structure with an elastic layer enhances its stability. This effect is particularly pronounced for sufficiently thick elastic layers, as shown in Figure \ref{fig:caseIII-layered-buckling-te08}~(a) and (b), and is especially effective in the high $\bar{k}$ regime. Another important finding is that the presence of the elastic layer can suppress the sensitivity of the critical pressure to the applied voltage over a certain range. As shown in Figure \ref{fig:caseIII-layered-buckling-te08}~(c), at relatively low voltages, the critical pressure for each mode is not significantly affected by the voltage, implying that the bilayer structure can better resist the loss of stability caused by the voltage.
\blue{At higher voltages, the neutral curves become non-monotonic, particularly for higher circumferential modes such as $n=5$, and a given pressure may correspond to more than one neutral voltage.}
Overall, for internal pressure actuation, the use of an elastic layer is a highly effective strategy for improving stability.

\section{Numerical post-buckling analysis}
In the previous section, the incremental analysis allowed us to identify the onset of the instability and the corresponding critical modes. However, such an approach provides no information on the evolution of the bifurcated configurations far from the critical point. In the following, we complement the linear analysis with finite element simulations of the fully nonlinear electroelastic problem. We focus on three representative cases, corresponding to axial-stretch, voltage, and pressure control, respectively.

\subsection{Algorithm of the numerical simulations}
The numerical implementation is carried out using the finite element library FEniCS \cite{langtangen2017solving}. Since a direct enforcement of incompressibility can make the three-dimensional nonlinear problem particularly demanding, we adopt a nearly incompressible formulation. More precisely, the elastic energy density in each layer is taken as
\begin{equation}
	\Psi_{\mathrm{num,\,el}}^\ell(\tens F)
	=-\frac{\mu^\ell G^\ell}{2}
	\ln\left(1-\frac{\bar I_1-3}{G^\ell}\right)
	+\frac{\mu^\ell K}{2}(\ln J)^2,
	\qquad \ell\in\{\mathrm d,\mathrm e\},
	\label{eq:numerical-energy}
\end{equation}
where $\bar I_1=\tr\bar{\tens C}$, $\bar{\tens C}=J^{-2/3}\tens F^T\tens F$, and $K$ is a dimensionless bulk penalty. In the dielectric layer, the electric enthalpy $-\epsilon J\Grad\phi\cdot\tens C^{-1}\Grad\phi/2$ is added to Eq.~\eqref{eq:numerical-energy}. In the simulations, we set $K=100$.

For a prescribed axial stretch, we write the deformation as
\begin{equation}
	\vect\chi_h(\vect X)=\tens F_{\lambda_z}\vect X+\vect u_h(\vect X),
	\qquad
	\tens F_{\lambda_z}=\diag(\lambda_z^{-1/2},\lambda_z^{-1/2},\lambda_z),
	\label{eq:numerical-deformation}
\end{equation}
so that $\tens F=\tens F_{\lambda_z}+\Grad\vect u_h$. For $\bar k>0$, the computational domain has height $H=\pi/k$, corresponding to half of the axial wavelength selected by the incremental analysis. The correction $u_{h,z}$ is set to zero at the two end sections, whereas the radial and circumferential displacements are left free. \red{Consistent with Section~2.2, the electric potential is prescribed at the inner electrode ($R=R_i$) and the interfacial electrode ($R=R_m$), and is held at the interfacial-electrode potential throughout the passive elastic layer.} The pressure is applied as a follower load on the deformed inner wall by adding
\[
	P\int_{R=R_i}\delta\vect u\cdot\operatorname{cof}(\tens F)\vect N\mathrm dA,
\]
to the weak form, where $\delta \vect{u}$ denotes the test function.

The displacement field is approximated using continuous piecewise quadratic functions and the electric potential using continuous piecewise linear functions. Two global constraints on the in-plane translations and one on the rotation about the cylinder axis are introduced through scalar Lagrange multipliers in order to remove rigid body motions.

A small geometrical imperfection is applied to the reference mesh to select the desired bifurcated branch. For the three-dimensional calculations, it is taken in the form
\begin{equation}
	\begin{split}
		u_R^{\mathrm{imp}}      & =d_h\cos(n\Theta)\cos(kZ), \\
		u_\Theta^{\mathrm{imp}} & =d_h\sin(n\Theta)\cos(kZ), \\
		u_Z^{\mathrm{imp}}      & =d_h\sin(kZ),
	\end{split}
	\label{eq:numerical-imperfection}
\end{equation}
where $n$ and $k$ are chosen according to the mode predicted by the incremental analysis. We use $d_h=10^{-4}$ in the three-dimensional simulations. For the exact $\bar k=0$ mode, the fields are independent of $Z$ and we solve a two-dimensional problem on the annular cross-section. The annular mesh is generated directly in two dimensions and perturbed using the in-plane part of Eq.~\eqref{eq:numerical-imperfection}, with $d_h=5\times10^{-5}$.

The equilibrium branches are traced by a pseudo-arclength continuation algorithm implemented in BiFEniCS \cite{Riccobelli_2021}. At each continuation step, a secant predictor is used and the nonlinear equilibrium equations are solved by Newton's method. The arclength increment is automatically adapted during the continuation, allowing the algorithm to pass limit points that cannot be followed by a simple parameter continuation. For axial-stretch and pressure control, the voltage is first increased from zero to the prescribed value by parameter continuation; the converged state is then used as the initial condition for the arclength continuation in $\lambda_z$ or $\bar P$, respectively. Under voltage control, the arclength continuation is instead performed directly on the potential difference $\bar{V}$.

To quantify the amplitude of the instability, we introduce
\begin{equation}
	\Delta r_o=\dfrac{\max_{\Theta,Z} r(R_o,\Theta,Z)-\min_{\Theta,Z} r(R_o,\Theta,Z)}{R_o},
	\label{eq:numerical-amplitude}
\end{equation}
where the maximum and minimum are evaluated on the external surface of the tube. Since all lengths are normalized by $R_o$ in the numerical calculations, $\Delta r_o$ is dimensionless. The critical values marked in the following bifurcation diagrams are determined from the incremental analysis of the previous section.

\subsection{Results of the numerical simulations}
For all the simulations presented below, we take $\bar\mu=5$, $t^{\mathrm d}=0.8$, $t^{\mathrm e}=0.9$, and $G^{\mathrm d}=G^{\mathrm e}=46.3$.

\subsubsection{Case I: axial-stretch control}
\begin{figure}[t!]
	\centering
	\includegraphics[width=\textwidth]{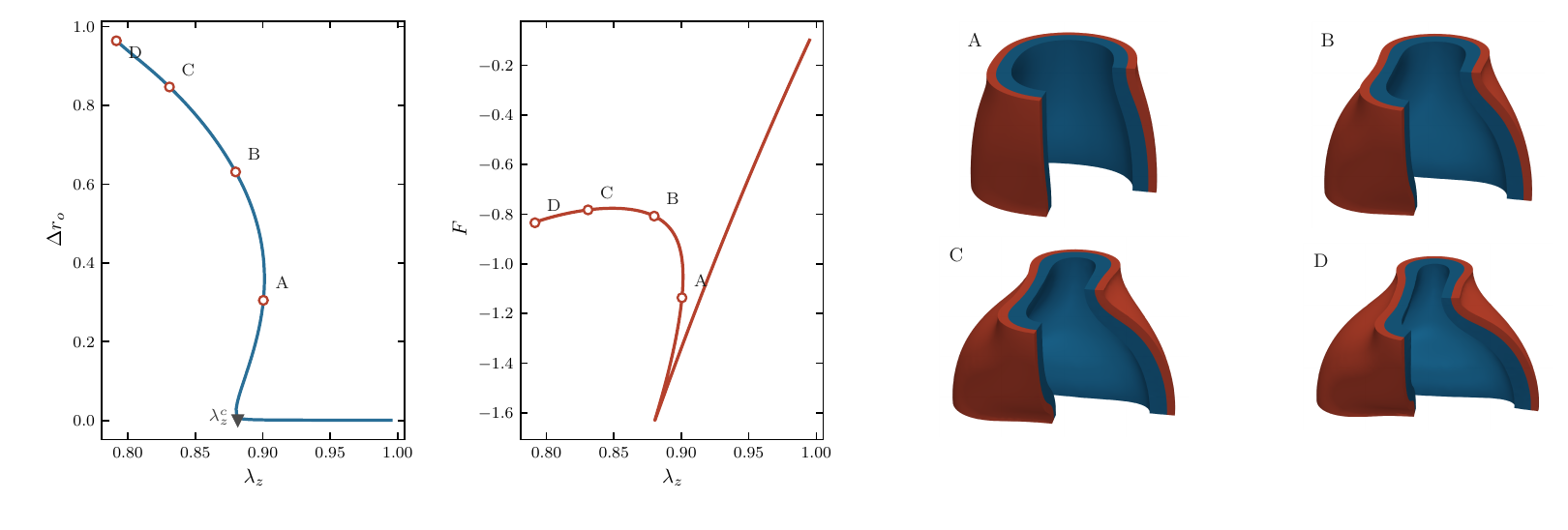}
	\caption{Post-buckling response under axial-stretch control for
		$\bar V=0.3$, $\bar P=0$, $n=2$, and $\bar k=0.5$. The left and
		middle panels show the outer-radius amplitude $\Delta r_o$ and axial
		resultant $F$ versus $\lambda_z$, respectively. The triangular marker
		indicates the critical stretch predicted by the
		incremental analysis. Configurations A--D illustrate the nonlinear
		development of the buckling mode.}
	\label{fig:postbuckling-stretch}
\end{figure}
We first consider a tube subject to a fixed voltage $\bar V=0.3$ and zero pressure, while the axial stretch is progressively reduced. From the incremental analysis, the selected mode has $n=2$ and $\bar k=0.5$, with a critical stretch $\lambda_z^c\simeq 0.881533$. Figure~\ref{fig:postbuckling-stretch} shows that the numerical bifurcation point is in excellent agreement with the linear prediction. The bifurcated branch is subcritical, with a turning point around $\lambda_z\simeq 0.9$.

The middle panel of Figure~\ref{fig:postbuckling-stretch} shows a force-deformation diagram, where $F$ is applied axial force. Along the homogeneous branch, reducing $\lambda_z$ requires an increasingly compressive axial force. Once buckling develops, the magnitude of this force is strongly reduced, showing that the DE buckling leads to an axial relaxation. The configurations A--D illustrate the same process in physical space. Despite $B$ is on the bifurcated branch, we observe that the axial force is still decreasing.

\red{Additional simulations at $\bar V=0.2$ and $0.4$, with the same reference geometry, material parameters and imperfection as Figure~\ref{fig:postbuckling-stretch}, retain the subcritical nature of the bifurcation and the finite-amplitude turning point observed at $\bar V=0.3$, indicating persistence of the subcritical response over the three investigated voltage values. In this parameter regime, we do not observe any crossover in the critical mode, which is always with $n=2$. Nevertheless, we cannot exclude possible secondary bifurcations, which will be the objective of a possible future study.}

\subsubsection{Case II: voltage control}
\begin{figure}[t!]
	\centering
	\includegraphics[width=\textwidth]{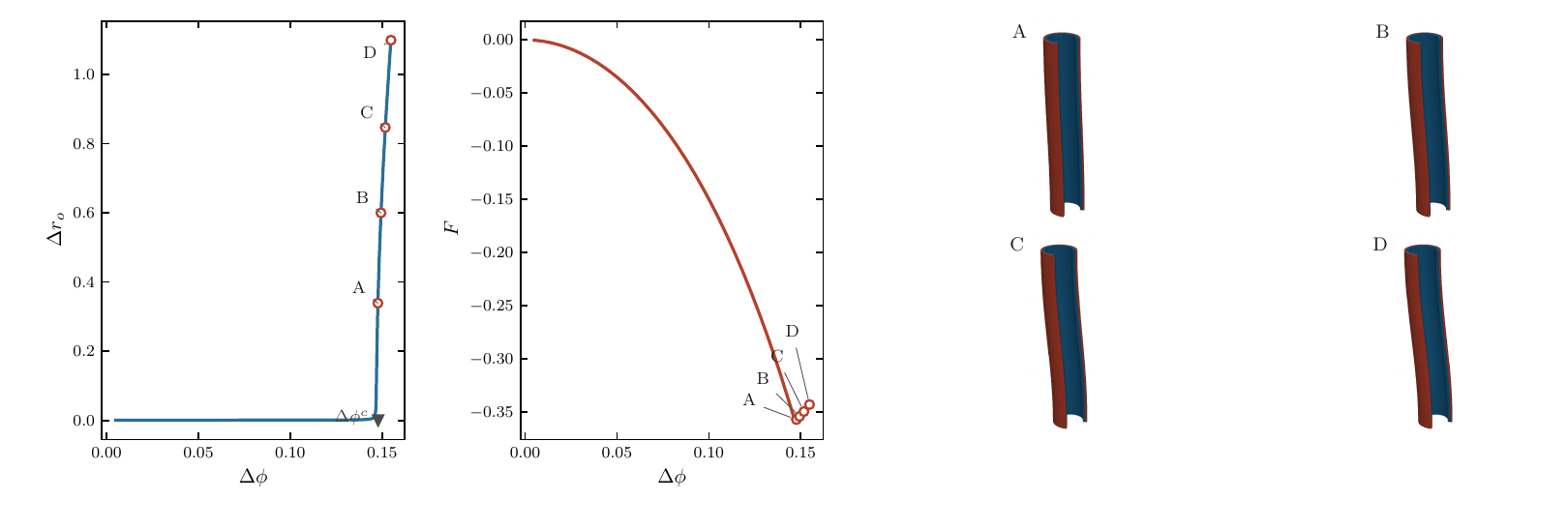}
	\caption{Post-buckling response under voltage control for
		$\lambda_z=1$, $\bar P=0$, $n=1$, and $\bar k=0.08$. The left and
		middle panels show $\Delta r_o$ and $F$ versus $\Delta\phi$,
		respectively. The triangular marker indicates the critical voltage
		predicted by the incremental analysis. Configurations A--D show the
		deformation along the nonlinear branch.}    \label{fig:postbuckling-voltage}
\end{figure}
We next investigate voltage actuation by fixing $\lambda_z=1$ and $\bar P=0$. For the case studied here with $\bar k=0.08$, the first instability is the $n=1$ mode. The numerical branch starts in correspondence with the critical voltage predicted by the incremental analysis.

The axial force reaches its compressive peak value close to the onset and then relaxes along the bifurcated branch. In Figure~\ref{fig:postbuckling-voltage} (right), we show the buckled shape, where a sinusoidal pattern along the axial length develops.

\subsubsection{Case III: pressure control}
\begin{figure}[t!]
	\centering
	\includegraphics[width=0.95\textwidth]{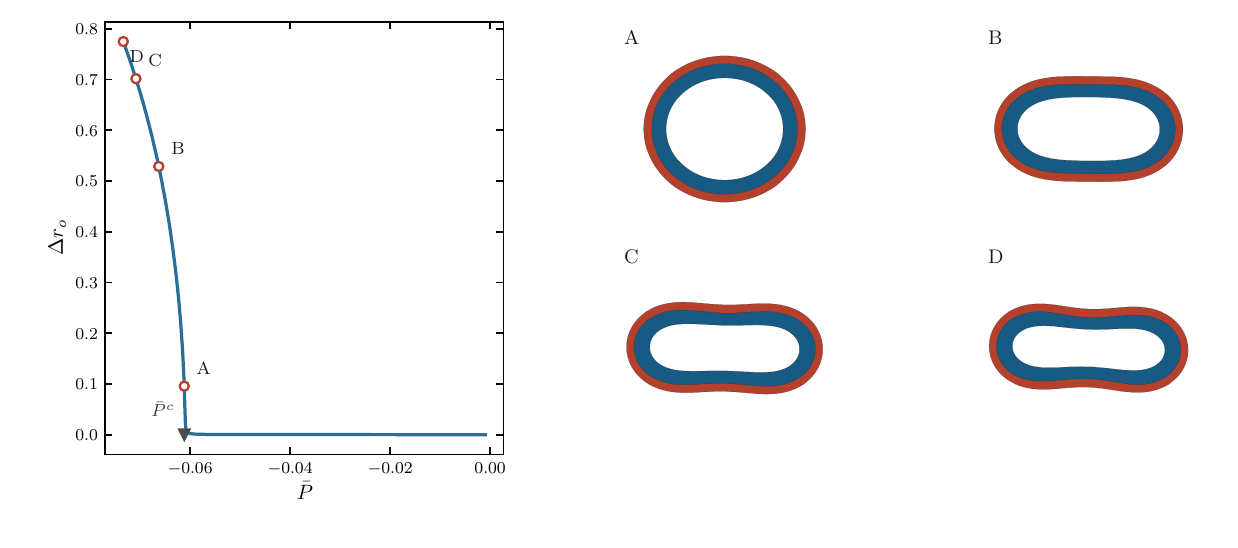}
	\caption{Post-buckling response under pressure control for the exact
		$\bar k=0$ mode, with $\lambda_z=1$, $\bar V=0.3$, and $n=2$. The
		left panel shows $\Delta r_o$ versus $\bar P$ and the triangular marker
		indicates the critical pressure $\bar P^c=-0.0611591$. Configurations
		A--D show the progressive development of the two-lobed cross-sectional
		mode.}
	\label{fig:postbuckling-pressure}
\end{figure}
Finally, we consider pressure actuation at fixed $\lambda_z=1$ and $\bar V=0.3$. The incremental analysis predicts that the first instability occurs in the limit $\bar k=0$ and is associated with the circumferential mode $n=2$. Since this mode is exactly uniform along the axial direction, here we solve the reduced two-dimensional problem under plane strain. The critical pressure predicted by the incremental analysis coincides with the onset of the nonlinear branch in Figure~\ref{fig:postbuckling-pressure}.

Differently from the axial-stretch-controlled case, the bifurcation in this case is supercritical, with the amplitude increasing as $\bar P$ becomes more negative. The snapshots illustrate the nonlinear evolution of the $n=2$ mode: the almost circular cross-section first becomes oval, then progressively flattens and eventually develops a two-lobed, concave shape visible in configurations C and D.

\section{Discussion and concluding remarks}

We have investigated the deformation and buckling of a dielectric-elastomer tube bonded to a passive elastic layer under combined axial, electrical and pressure loading. The finite electroelastic deformation provides the base state for a three-dimensional incremental analysis, while nonlinear finite element continuation follows selected modes beyond their onset. Together, these analyses identify how the loading protocol and the properties of the outer layer determine the critical mode and its subsequent evolution.

Voltage changes both the critical load and the character of the instability. In particular, sufficiently strong electrical actuation can produce an instability under axial extension, alongside the buckling modes associated with compression. Bonding a passive layer to the dielectric tube enlarges the stability region and can suppress this extension-induced instability for the material and geometric parameters studied here. Its thickness also affects which circumferential and axial modes become critical. This gain in stability comes with a mechanical cost: a thicker outer layer requires a greater voltage or pressure magnitude to produce a prescribed deformation. Layer thickness therefore controls the balance between actuation and stability.

\red{Our results provide quantitative guidance for selecting the coating thickness and stiffness. For the conditions of Figure~\ref{fig:tensile-phase-map}, the boundary occurs at $t^{\mathrm e}\simeq0.9$ for $\bar\mu=5$ and at $t^{\mathrm e}\simeq0.95$ for $\bar\mu=10$. Within the investigated parameter range,
	\blue{selecting a coating with $t^{\mathrm e}$ below the corresponding boundary value} suppresses the tensile instability defined by the criterion used in Figure~\ref{fig:tensile-phase-map}. Thus, increasing the stiffness ratio from $5$ to $10$ reduces the required relative coating thickness by approximately one half. This benefit must be balanced against the actuation requirement: Figure~\ref{fig:caseII-deformation} shows that a thicker coating requires a higher voltage to achieve the same inner circumferential stretch. For a prescribed target deformation, the coating should therefore be selected together with the loading path, using the equilibrium response to determine the required actuation and the corresponding bifurcation boundary to assess stability.}

The nonlinear finite element calculations connect these critical conditions to distinct post-buckling responses. Under axial-stretch control, the selected mode develops along a subcritical branch with a turning point and a marked relaxation of the axial force. Under voltage control, the predicted non-axisymmetric mode emerges at the critical voltage and the compressive axial force subsequently relaxes. Under pressure control, the axially uniform two-lobed mode develops along a supercritical branch as the internal pressure becomes more negative, progressively changing the cross-section from nearly circular to concave. In all three cases, the onset obtained by nonlinear continuation agrees with the corresponding incremental prediction.

\red{The present study focuses on how the thickness and stiffness of the passive coating affect the stability of the dielectric tube, with $G^{\mathrm d}=G^{\mathrm e}=46.3$ fixed throughout. The absence of a parameter study over different Gent parameters is a limitation of the present results. These parameters control limiting extensibility and strain stiffening \cite{Gent_1996}, and their influence on bifurcation has been examined for Gent dielectric plates by Dorfmann and Ogden \cite{DorfmannOgden_2019_plate}. For a layer $\ell\in\{\mathrm d,\mathrm e\}$, reducing $G^\ell$ from $46.3$ to $10$ brings pronounced stiffening into play at a smaller deformation and reduces the admissible range of deformation. Increasing it to $100$ weakens the stiffening at the same admissible deformation, while $G^\ell\to\infty$ recovers the neo-Hookean model. Consequently, changing $G^\ell$ can alter the equilibrium response, the local electric field and the incremental stiffness contrast between the layers, and hence shift the instability thresholds or change the critical mode.

	The ideal dielectric assumption is another limitation. The permittivity $\epsilon$ is taken to be constant during the deformation, so the model includes the geometric electromechanical coupling but excludes any additional dependence of permittivity on deformation or electric field. Such effects would modify the equilibrium response and incremental electroelastic moduli, and may therefore shift the predicted stability boundaries. Dielectric breakdown is also not considered in our study. If the maximum local electric field reaches the material's breakdown strength before a predicted bifurcation, electrical failure would prevent that bifurcation from being reached along the prescribed loading path. Conversely, remaining below the breakdown limit does not exclude structural instability. As illustrated by the separate treatment of instability and breakdown in dielectric tubes \cite{Su_2020_instability_tube}, both limits must be assessed. The present maps therefore describe structural bifurcation within the adopted constitutive model, rather than complete safe-operating regions.

	We note that the predicted stability boundaries also depend on the assumption of perfect bonding between the layers. If the interface has finite normal or tangential stiffness, relative opening or sliding would alter stress transfer and the mechanical restraint provided by the coating, which could in turn shift the critical loads and change the preferred instability modes. If debonding occurs, the resulting local release of this restraint could promote localized buckling or interfacial failure before the thresholds predicted for the perfectly bonded tube are reached. However, the direction and magnitude of these changes depend on the interfacial constitutive response, the extent of debonding and the loading path. A quantitative assessment would therefore require an interface model with independently determined stiffness and adhesion parameters. }

For tubular dielectric actuators, these results provide a way to select the passive-layer thickness and loading path according to the required deformation and stability margin. The predictions describe quasi-static, perfectly bonded Gent bilayers with an ideal dielectric response and the prescribed mechanical and electrical boundary conditions. In a physical device, rate dependence, interfacial adhesion and electrical breakdown can further constrain the operating range. Measurements of the critical modes and post-buckling shapes under controlled voltage and pressure would test the predicted mode transitions and establish how the stability margins translate to actuator prototypes.

\bibliographystyle{abbrv}
\bibliography{refs}
\end{document}

%% file: defs.tex
\theoremstyle{plain} 

\newtheorem*{rem*}{Remark}

\DeclareMathOperator{\grad}{grad}
\DeclareMathOperator{\Diver}{Div}
\DeclareMathOperator{\Grad}{Grad}

\DeclareMathOperator{\tr}{tr}

\DeclareMathOperator{\diag}{diag}

\DeclareMathOperator{\Curl}{Curl}

\usepackage{mathtools}
\usepackage{pgfplots}
\pgfplotsset{/pgf/number format/use comma,compat=newest}

\renewcommand\epsilon{\varepsilon}
\newcommand{\R}{\mathbb{R}}

\newcommand{\vect}[1]{\boldsymbol{#1}}
\newcommand{\tens}[1]{\mathsf{#1}}